\documentclass{article}
\usepackage{authblk}
\usepackage[utf8]{inputenc}
\usepackage[left=2cm,right=2cm,top=1.5cm,bottom=1.5cm]{geometry}
\usepackage{amsmath}
\usepackage{amssymb}
\usepackage{comment}
\usepackage{graphicx}
\usepackage{subfig}
\usepackage{mathtools}
\usepackage{mathpazo}
\usepackage[mathpazo]{flexisym}
\usepackage{breqn}
\usepackage{verbatim}
\usepackage{xcolor}
\usepackage{ulem}
\usepackage{placeins}
\usepackage{hyperref}
\usepackage{soul}
\hypersetup{
    colorlinks=true,
    linkcolor=blue,
    filecolor=magenta,      
    urlcolor=cyan,
    citecolor=teal
    }
\usepackage{comment}
\graphicspath{{figs/}}

\usepackage[style=phys,url=false]{biblatex}
\DeclareFieldFormat{titlecase}{#1}
\DeclareFieldFormat{title}{#1}
\DeclareFieldFormat{citetitle}{#1}
\appto\bibsetup{\emergencystretch=3em}

\title{Interaction of a kink front with a Schwarzschild-like background}
\author[1]{Jacek Gatlik\thanks{Corresponding author: \href{mailto:jacek.gatlik@agh.edu.pl}{jacek.gatlik@agh.edu.pl}}}
\author[2]{Tomasz Dobrowolski}
\author[1]{Zofia Bryłowska}
\author[3]{Jean-Guy Caputo}
\author[4]{Panayotis G. Kevrekidis}
\affil[1]{\textit{AGH University of Krakow, Faculty of Physics and Applied Computer Science, 30-059 Krakow, Poland}}
\affil[2]{\textit{Department of Physics and Applied Mathematics, University of the National Education Commission in Krakow, Podchor\c{a}\.zych  2, 30-084 Cracow, Poland}}
\affil[3]{\textit{Laboratoire de Math\'{e}matiques, INSA de Rouen, Avenue de l'Universit\'{e}, 76801 Saint-Etienne du Rouvray, France}}
\affil[4]{\textit{Department of Mathematics and Statistics, University of Massachusetts, Amherst, Massachusetts 01003-4515, USA}}
\date{\today}

\begin{document}
\maketitle

\begin{abstract}
We investigate the dynamics of a kink front in the $\phi^4$ model propagating in a fixed Schwarzschild-like gravitational background generated by a massive object of finite size. We develop an effective description of the front using an unconventional collective-coordinate ansatz in which the background geometry is incorporated directly into the kink profile through a metric-dependent width. This allows the kink profile to adapt explicitly to the curved geometry, in contrast to the conventional ansatz based on the front position and thickness. The modification substantially improves the reduced description, yielding excellent agreement with numerical simulations of the full field equations over a broad range of parameters. We also investigate the interaction between the propagating front and the massive object. As the front approaches the object, its profile bends away from it, and this resembles a repulsive gravitational field. This effect becomes more pronounced as the mass increases. Our analysis reveals that the observed apparent repulsion originates from the generalized stress induced in the domain-wall front by the curved spacetime geometry rather than from a genuinely repulsive gravitational interaction. The corresponding force acts in the opposite direction to the attractive force associated with the effective potential and, when dominant, leads to a deformation of the front resembling that produced by a repulsive interaction with the star.
Our results demonstrate the importance of incorporating the metric directly into the ansatz to construct accurate effective models of extended nonlinear waves in curved spacetime and reveal a nontrivial gravitational interaction involving domain-wall-like waves.
\end{abstract} \hspace{10pt}

\section{Introduction}
Nowadays, topological defects are observed in a wide range of physical systems~\cite{MantonSutcliffe2004,Pismen1999}. They may arise during phase transitions when different spatial regions select different vacuum states, preventing the field from relaxing continuously to a uniform configuration. Depending on the symmetry-breaking pattern and the topology of the vacuum manifold, the resulting structures may take the form of domain walls, vortices, strings, monopoles, or more complicated defects.
Examples include quasi-one-dimensional ferromagnetic materials with easy-plane anisotropy \cite{Jongh1981,Steiner1983}, ferroelectrics \cite{Liu2022,Guillaume2020}, superfluids \cite{McClintock1999}, superconductors \cite{Halperin2007,Iguchi2023}, and liquid crystals \cite{Lavrentovich2001}. Although the microscopic mechanisms differ, many of these systems are described by closely related nonlinear field equations. The possible existence of topological defects in high-energy physics \cite{Gripaios2018} and cosmology \cite{Durrer1999} is more speculative, but such structures arise naturally in theories involving spontaneous symmetry breaking. It has also been suggested that the decay of topological defects could contribute to the formation of dark matter \cite{Hindmarsh2014}.

In the cosmological context, the cooling of the early Universe was most likely accompanied by a sequence of phase transitions. During these transitions, spatially separated regions could select different vacuum states, leading to the formation of defects. A defect may be viewed as a localized region in which the field remains close to a state of higher symmetry, embedded in a phase of lower symmetry. In this sense, topological defects can
be thought of as relics of a phase with higher symmetry embedded in an environment in which the symmetry is reduced. Domain walls separate regions corresponding to disconnected vacuum states, cosmic strings are associated with nontrivial winding around the vacuum manifold, and monopoles are localized defects with nontrivial spherical topology~\cite{MantonSutcliffe2004,DoddEilbeckGibbonMorris1982}.

Domain walls have also been considered as possible constituents of dark matter \cite{Derevianko2014}. 
Interestingly, their existence may be subject to experimental verification. In particular, experiments have been proposed to search for signatures of interactions between ordinary matter and domain walls associated with axion-like fields as these structures pass through our Galaxy \cite{Pospelov2013}. The observation of such signatures could provide experimental evidence for the existence of domain walls.

The gravitational properties of domain walls are particularly interesting because their stress-energy tensor contains not only positive energy density but also tension along the wall. In general relativity, these stresses may produce effects that differ qualitatively from the gravitational attraction generated by ordinary matter. In particular, the spacetime of an infinitely extended planar domain wall was studied in Ref. \cite{Ipser1984}, where it was shown that test particles move away from the wall rather than towards it. This repulsive behaviour results from the specific structure of the wall stress-energy tensor and does not require negative energy density.
This effect is of interest in the broader context of cosmic acceleration. The observed accelerated expansion of the Universe is commonly attributed to a positive cosmological constant or, more generally, to a component with sufficiently negative pressure. Although conventional domain-wall networks cannot provide a realistic explanation of the present acceleration, individual walls offer a useful example of matter whose gravitational behaviour is strongly influenced by tension.
The planar wall is, however, an idealized configuration. Realistic walls may be curved, finite, or closed. For a spherical wall, the surface tension generates a tendency to reduce its area and therefore drives collapse. Interestingly, this collapse may continue even when a gravitating object, such as a star, is placed at the centre of the sphere \cite{Caputo2024}. The dynamics is then determined by the competition between wall tension, self-gravity, the gravitational field of the central object, and effects associated with the finite thickness of the wall.

The interaction of domain walls with curved spacetime has been investigated in several studies. In one of the earliest investigations of the subject, the existence of static, axisymmetric thick domain walls intersecting a Schwarzschild black hole was numerically demonstrated for both the $\phi^4$ and sine-Gordon models \cite{Morisawa2000}. This analysis was subsequently extended to domain walls located at different distances from the black hole. It was shown that the Nambu–Goto approximation breaks down near the event horizon, where significant distortions of the scalar-field energy density occur, and that gradients of the pressure normal to the wall play an important role in determining its equilibrium configuration \cite{Morisawa2003}. The dynamical evolution of domain walls in black-hole spacetimes was later investigated in \cite{Ficek2018}, where the passage of planar $\phi^4$ domain walls through Schwarzschild, Kerr, and Reissner–Nordström black holes was studied numerically. The simulations revealed substantial deformations of the walls and the formation of transient oscillatory structures. An analytical argument was also presented, suggesting an 
outward motion of domain walls initially at rest near a black hole. Building on these earlier investigations, the present work takes a further step toward developing an effective description of domain-wall dynamics in curved spacetime by incorporating the coupled evolution of the wall position and thickness.

Although a complete description of such a system requires solving nonlinear field equations in curved spacetime the dominant dynamics can often be captured by an effective model based on collective variables. In this approach, the wall position, local width, and possible deformations are treated as dynamical degrees of freedom. The aim of the present work is to construct such an effective description for a domain wall evolving in a nontrivial gravitational background and to identify how spacetime geometry influences its motion and thickness.

In the present work, we study a 2+1 dimensional toy model of the interaction of a domain wall with a star-type object. In our investigations we neglect backreaction of the gravitational background on the presence and deformation of the domain wall, although the
latter would admittedly be a particularly interesting subject in its own
right~\cite{floyd}.

The paper is organized as follows. In \hyperref[sec2]{Sec. 2}, we introduce the theoretical framework of the model. \hyperref[sec2.1]{Section 2.1} presents the Schwarzschild geometry written in Cartesian coordinates, which provides the gravitational background considered throughout the work, while \hyperref[sec2.2]{Sec. 2.2} formulates the scalar-field model governing the evolution of the domain wall in this curved space-time. In \hyperref[sec3]{Sec. 3}, we turn to the dynamics of a planar domain wall propagating in the gravitational background. \hyperref[sec3.1]{Section 3.1} specifies the initial and boundary conditions used in the analysis, whereas \hyperref[sec3.2]{Sec. 3.2} develops an effective description of the planar domain-wall motion. The predictions of the full field model and of the effective approaches are then compared in \hyperref[sec4]{Sec. 4}, where the numerical results are presented and discussed. Finally, \hyperref[sec5]{Sec. 5} summarizes the main conclusions and outlines possible directions for further investigations and future challenges.

\section{Model description}
\label{sec2}
In this section, we introduce the theoretical framework used to describe the interaction of a planar domain wall with a static gravitational background. We first specify the space-time geometry generated by a spherically symmetric object of finite radius and constant density, using the Schwarzschild exterior solution together with its constant-density interior counterpart. Since our subsequent analysis is performed in $2+1$ dimensions, we then introduce a reduced geometry obtained from the corresponding $3+1$-dimensional metric. Finally, on this fixed curved background, we formulate the scalar-field model governing the evolution of the kink front, which serves as the lower-dimensional analogue of a domain wall.
\subsection{Schwarzschild solution in Cartesian coordinates}
\label{sec2.1}
We consider the metric of a static spherically symmetric spacetime in Cartesian coordinates
\begin{equation}\label{ds2}
  \begin{array}{c}
d s^2 = A(r) dt^2 -  \left( 1+\frac{x^2}{r^2} F(r)  \right) d
x^2 -  \left( 1+\frac{y^2}{r^2} F(r)  \right) d y^2 - \\ \left(
1+\frac{z^2}{r^2} F(r)  \right)d z^2 -  \frac{2}{r^2} \, F(r)
\left( x y dx dy + x z dx dz + y z dy dz \right)
  ,
  \end{array}
\end{equation}
where $r=\sqrt{x^2 + y^2 + z^2}.$ The functions $A(r)$ and $F(r)=B(r)-1$ present in the above formula define the Schwarzschild exterior and the Schwarzschild constant-density interior solution \cite{Florides1974,Schwarzschild1916}

\begin{equation}
\label{A}
A(r) = \left(1 - \frac{2 M_s}{r} \right) \Theta(r-R_s) +
\frac{1}{4} \left( 3 \sqrt{1 - \frac{2 M_s}{R_s}} - \sqrt{1 - \frac{2 M_s r^2}{R_s^3}}\right)^2 \Theta(R_s-r) \\
\end{equation}
and
\begin{equation}
\label{B}
    B(r) = \frac{1}{1 - \frac{2 M_s}{r}} \, \Theta(r-R_s) + \frac{1}{1 - \frac{2 M_s r^2}{R_s^3}} \, \Theta(R_s - r) .
\end{equation}
where $M_s = \frac{4}{3} \pi R_s^3 \rho .$
The explicit forms of these functions and their implementation in the numerical simulations are discussed in \hyperref[AppendixA]{Appendix A}.
Metric \eqref{ds2} along with functions \eqref{A} and \eqref{B} describes the metric outside and inside a spherical object with mass $M_s$, radius $R_s$ and constant density $\rho$. Moreover, inside the star  $A(r)>0$ and therefore $r^2 > R_s^2 (9 - \frac{4 R_s}{M_s})$. This condition is automatically fulfilled for  $M_s<\frac{4}{9} \,R_s$. For this reason we will limit our consideration to masses smaller than this value.
The assumption of constant density approximates the interior of a neutron star quite well. In this paper, we will consider a much simpler toy model in $2+1$ dimensions, motivated by the solution presented above. This geometry is defined by the metrics of the form
\begin{equation}\label{ds2-dim2}
d s^2 = A(r) dt^2 -  \left( 1+\frac{x^2}{r^2} F(r)  \right) d
x^2 - \left( 1+\frac{y^2}{r^2} F(r)  \right) d y^2 - \frac{2}{r^2}
\, F(r)  x y dx dy,
\end{equation}
and is intersection of the space described by the metric \eqref{ds2} in the $x-y$ plane. In this metric $r=\sqrt{x^2 + y^2}.$
Our intention is that the 2+1 dimensional system under consideration models the behavior of a $3+1$ dimensional system.
Obviously, there are significant differences between gravity in $3+1$ and $2+1$ dimensions \cite{Giddings1984, Staruszkiewicz1963, Deser1984, Deser1989}.
It is worth emphasizing that we do not provide a complete description of the gravitational interaction between a star-like object and a membrane.
In fact, we describe  the behavior of a scalar field in a curved space-time with fixed background. Such a situation corresponds to the motion of a light membrane in the gravitational field of a massive star.

\subsection{Scalar field model in Schwarzschild geometry}
\label{sec2.2}
In this article, we study the evolution of a kink front in Schwarzschild like
geometry in $2+1$ dimensions.  Our model provides  a simplified representation of the interaction of the domain wall with the gravitational center which has the form of 
a rotationally symmetric object with constant density localized within a region of radius $R$. It is, in a sense, a two-dimensional analogue of a neutron star.
 The action of a scalar field on a curved background is
\begin{equation}\label{S}
S =  \int d^3 x \sqrt{|g|} \, {\cal L} = \int d^3 x \sqrt{|g|} \left[ \frac{1}{2} \, g^{\mu \nu}
\partial_{\mu} \phi \partial_{\nu} \phi - V(\phi) \right] ,
\end{equation}
where the potential we choose in the form that defines the $\phi^4$ model i.e. $V(\phi) = \frac{1}{4} (\phi^2 - 1)^2$. 
Here, in 2+1 dimensions we denote $(\mu)=(0,j)$ and $(j)=(1,2)$.
 The action \eqref{S} leads to the equation of motion
\begin{equation}\label{eq-g}
\frac{1}{\sqrt{|g|}} \,\partial_{\mu} \left( \sqrt{|g|} \,g^{\mu \nu}
\partial_{\nu} \phi \right) + \frac{\delta V(\phi)}{\delta \phi} = 0 .
\end{equation}
For the metric given by formula \eqref{ds2-dim2}, this equation can be written in a more developed form
\begin{eqnarray}\label{field-eq}
\partial_t^2 \phi - G \left\{ \partial_x \left( G (1+\frac{y^2}{r^2} F ) \partial_x \phi \right) +
\partial_y \left( G (1+\frac{x^2}{r^2} F ) \partial_y \phi \right)
- \right.
\\
\left.  \partial_x \left( G \,\frac{x y}{r^2} F  \partial_y \phi
\right) - \partial_y \left( G \,\frac{x y}{r^2} F  \partial_x \phi
\right) \right\}  +  A \phi^3 - A  \phi =
 0 , \nonumber
\end{eqnarray}
where, to shorten the notation, we introduced the function  $G(r)
=\sqrt{\frac{A(r)}{B(r)}}.$ 
In this model, there exist kink-front solutions that are analogues of domain walls in $3+1$ dimensions.

\section{Dynamics of a planar domain wall in a gravitational background}
\label{sec3}
The dynamics of a planar domain wall propagating in the gravitational background  is analyzed at two complementary levels. First, the evolution of the kink front is studied within the full scalar-field model \eqref{field-eq}, with appropriate initial and boundary conditions imposed for the numerical simulations. The initial conditions are chosen so that they can be consistently reproduced within the Ansätze defining the effective models.
Next, a reduced description is constructed by projecting the field dynamics onto collective variables characterizing the local position and thickness of the front. This formulation leads to effective equations of motion and makes it possible to investigate how the gravitational background influences both the propagation of the wall and its local deformation.
\subsection{Initial and Boundary Conditions for the Domain-Wall Evolution}
\label{sec3.1}
In our numerical studies we model the evolution of a kink front moving with speed $v$ towards the massive object located at the center of the computational domain. To begin with, we shall impose appropriate initial conditions 
\begin{equation}
\label{wp-1a} \phi(0,x,y) =  \tanh\!\left( \zeta_0 \right),\;\;\; \zeta_0 = \frac{1}{\sqrt2}
K(y,x_0)\gamma_0\,(x-x_0) ,
\end{equation}
\begin{equation}
\label{wp-2}
\partial_t\phi(t,x,y) \big|_{t=0}
= v\, \left[ \frac{x_0}{R_0} \frac{\partial_R K}{K}\bigg|_{R=R_0}
\zeta_0 - \frac{1}{\sqrt2}K(y,x_0)\gamma_0 \right]
\operatorname{sech}^2 \left( \zeta_0 \right).
\end{equation}
In the above formulas, we have considered two forms of the function $K$: the standard choice $K=1$ and a gravity-dependent form that accounts for the influence of the gravitational background:
\begin{equation}
\label{wp-1b} K(y,x_0) = \sqrt{ \frac{B(R_0)}
{1+F(R_0)\dfrac{y^2}{R_0^2}} }, \qquad R_0^2=x_0^2+y^2 , \qquad \gamma_0 = \frac{1}{\sqrt{1-v^2}},
\end{equation}
where $x_0$ describes the position of the front at time $t=0$ along the $OX$ axis, and $v$ denotes its initial velocity. The rather complicated form of the function $K$ contains information about the geometry of the space in which the kink propagates. This choice of initial conditions is motivated, on the one hand, by consistency with the ansatz adopted in the construction of the effective model reducing the position of the kink front to the position of a string, and on the other hand, it helps suppress possible excitations of the front arising from a mismatch between the field configuration and the gravitational background. In this work, we also consider initial conditions in the form of a front that is not a straight line, but rather it is transversely modulated. In this case, the $x_0$ appearing in equations \eqref{wp-1a} and \eqref{wp-1b} is replaced by $X(y,0)$, which is described by the equation
\begin{equation}
    X(y,t=0) = X_0 + \lambda\sum_{n=1}^{N}\sin\left(\frac{2\pi n y}{L_{y}}\right).
    \label{modificationX0_full}
\end{equation}

The simulations are performed on the domain $[-L_x,L_x] \times [-L_y,L_y]$ where $L_y=40$ and $L_x=40$. The boundary conditions in $y$ are periodic $\phi(t,x,-L_y)=\phi(t,x,L_y)$ while those in $x$ correspond to vacuum values $\phi(t,-L_x,y)=-1$, $\phi(t,+L_x,y)=1$.  Although the metric contains an asymmetric contribution, the mixed terms in Eq. \eqref{field-eq} remain of the order of \(10^{-5}\) in magnitude at the boundaries, thereby ensuring the consistency of the imposed boundary conditions with the system's dynamics. The conditions presented here generate solutions in the form of a kink front propagating in the considered gravitational background.
Although the gravitational field generated by the star is rotationally symmetric, the configuration considered here, with the star located at the center of the computational domain and an initially straight domain-wall front perpendicular to the $x$-axis, exhibits reflection symmetry under $y \rightarrow -y$, with the symmetry axis coinciding with the $x$-axis and passing through the stellar center.
The only case considered in this study that does not exhibit reflection symmetry under $y \rightarrow -y$ is the propagation of an initially sinusoidal front in flat spacetime ($M_s=0$), with the initial configuration defined by Eq. \eqref{modificationX0_full}.
Consequently, when an initially planar kink front propagates toward and subsequently through the star, the disturbances induced by the gravitational interaction are symmetric with respect to this axis. In particular, the deformations developing near the upper and lower boundaries of the computational domain are equivalent.
Furthermore, the gravitational field is sufficiently weak near the boundaries that its influence on the numerical results is negligible, as also indicated by the analysis of the dynamical variable $\gamma$. In addition, within the time intervals considered in our simulations, no significant disturbances propagating along the kink front toward the boundaries of the computational domain were observed. These observations suggest that boundary-related effects do not play a significant role in the dynamics investigated here.

\subsection{Effective description of planar domain wall motion}
\label{sec3.2}
Here we carry out an effective description of the motion of a planar domain wall in the presence of a gravitating object described by a metric \eqref{ds2-dim2} based on the variable $X=X(t,y)$ describing the position of the line where the scalar field vanishes 
within the 2-dimensional space.  
We start the construction of the effective model with an expression for energy, which (remembering that we are conducting the description in $2+1$ dimensions) has the form: 
\begin{equation}
\label{E2}
    E = \int_{\sigma_t} \sqrt{\mid h^{(2)} \mid} \, n^{\mu} \xi^{\mu} T_{\mu \nu} \,\, d^2 x ,
\end{equation}
where the energy-momentum tensor for the considered scalar field is as follows
\begin{equation}
\label{T}
    T_{\mu \nu} = \nabla_{\mu} \phi \, \nabla_{\nu} \phi - g_{\mu \nu} \, {\cal L} .
\end{equation}
The Lagrangian density ${\cal L}$ is given by formula \eqref{S} and the covariant derivative of the scalar field is the ordinary partial derivative. The surface $\sigma_t$ of constant time in Eq. \eqref{E2} corresponds to the $x-y$ plane, in Cartesian Schwarzschild coordinates. We denote the unit vector normal to the surface of constant time by $n^{\mu}$ and $\xi^{\nu}$ is the Killing vector corresponding to the invariance of the metric with respect to time translations. We denote the determinant of the metric induced on a constant time surface $\sigma_t$ by $h^{(2)}$. The metric tensor in $2+1$-dimensional space-time and the induced metric on the considered constant-time surface are as follows
\begin{eqnarray}
\label{g-h}
 \left[g_{\mu \nu} \right]  = \begin{bmatrix}
      A(r) & 0 & 0 \\
      0 &  - 1 - \frac{x^2}{r^2} F(r) & -\frac{ x y}{r^2} F(r) \\
      0 & -\frac{ x y}{r^2} F(r) & - 1- \frac{y^2}{r^2} F(r) 
  \end{bmatrix} ,  \,\,\, \,  
   \left[h^{(2)}_{i j} \right]  = \begin{bmatrix}
      - 1 - \frac{x^2}{r^2} F(r) & -\frac{ x y}{r^2} F(r) \\
       -\frac{ x y}{r^2} F(r) & - 1- \frac{y^2}{r^2} F(r)  
  \end{bmatrix} \, .
\end{eqnarray}
Here, $A(r)$ is given by the formula \eqref{A}, while $F(r) = B(r)-1$ and $B(r)$ is given by the formula \eqref{B}.
The determinant of the induced metric on the surface of constant time is equal to $h^{(2)}=B(r)$.
In the case under consideration the normal vector and the Killing vector take a particularly simple form $n^{\mu} = [1/\sqrt{A(r)}, 0, 0 ] $ and $\xi^{\mu} = [1, 0, 0 ] . $  After taking into account the above facts, the expression for energy reduces to 
\begin{equation}
\label{E2-xy}
    E = \int_{-\infty}^{+\infty} \int_{-\infty}^{+\infty} \sqrt{\frac{B}{A}} \, T_{0 0} \,\,  d  x d y .
\end{equation}
Using the explicit form of the metric and the energy-momentum tensor of the scalar field, the energy functional in the model under consideration can be written in the following form
\begin{equation}
\label{E-2d}
E
=
\int
\sqrt{\frac{B}{A}}
\Bigg[
\frac12(\partial_t\phi)^2
+
\frac12\frac{A}{B}
\left(1+F\frac{y^2}{r^2}\right)(\partial_x\phi)^2
+
\frac12\frac{A}{B}
\left(1+F\frac{x^2}{r^2}\right)(\partial_y\phi)^2
-
\frac{A}{B}F\frac{xy}{r^2}
(\partial_x\phi)(\partial_y\phi)
+
\frac{A}{4}(\phi^2-1)^2
\Bigg]
\,dx\,dy . 
\end{equation}
Since we are interested primarily in the effective description of configurations of the domain-wall type, we choose an ansatz in which the scalar field has the characteristic kink-like form. Accordingly, we assume the following functional representation of the scalar field
\begin{equation}
\label{kink}
\phi(t,x,y) = \tanh \zeta(t,x,y) .
\end{equation}
With this ansatz, the derivatives of the scalar field can be expressed directly in terms of the derivatives of the auxiliary function $\zeta$. As a result, the energy functional can be expanded as
\begin{equation}
\label{E-zeta}
E
=
\int
\sqrt{\frac{B}{A}}\,
\operatorname{sech}^4\zeta
\Bigg[
\frac12 (\partial_t \zeta)^2
+
\frac{A}{2Br^2}
\Big(
(x^2+By^2)(\partial_x \zeta)^2
+
(Bx^2+y^2)(\partial_y \zeta)^2
-
2(B-1)xy\,(\partial_x \zeta)(\partial_y \zeta)
\Big)
+
\frac{A}{4}
\Bigg] 
dx\,dy .
\end{equation}
The choice of the function $\zeta$ and of its spatial and parametric dependence 
is the central step in the construction of the effective model. It specifies how the  field configuration is projected onto a reduced set of collective degrees of freedom. In the case considered here, the dynamics of the kink is reduced to variables describing the position of the wall, understood as the line where the scalar field vanishes, together with variables controlling the local thickness of the kink front. We propose a modified expression for $\xi$ that incorporates an additional function $K$
\begin{equation}
\label{zeta}
\zeta(t,x,y)=\frac{1}{\sqrt{2}}\,K(y,X(t,y))\,\gamma(t,y)\,(x-X(t,y)) .
\end{equation}
 In the standard version of the ansatz one simply takes $K=1$. In the present work, however, we also propose a second, less conventional effective model, in which $K$ is chosen in such a way as to provide a more accurate description of the gravitational interaction between the kink front and the object acting as the source of the gravitational field.
After substituting the collective-coordinate ansatz into the field energy and performing the integration over the transverse direction, the energy can be expressed entirely in terms of the effective variables.  In this way, the original field  problem is reduced to a one-dimensional effective field theory
\begin{equation}
\label{E-eff}
E
=
\int dy\,
\left[
\frac12 M (\partial_t X)^2
+
\frac12 m (\partial_t \gamma)^2
+
a (\partial_t X)(\partial_t \gamma)
+
\frac12 \alpha (\partial_y X)^2
+
\frac12 \beta (\partial_y \gamma)^2
+
b (\partial_y X)(\partial_y \gamma)
+
\kappa\,\partial_y X
+
\chi\,\partial_y \gamma
+
V
\right] .
\end{equation}
The resulting expression contains a set of effective coefficients which collect the geometric and dynamical information inherited from the original scalar-field model and from the gravitational background. Their explicit forms are rather lengthy and, for this reason, are presented separately in \hyperref[AppendixB]{Appendix B}. The corresponding effective Lagrangian density is obtained by separating the kinetic part from the effective energy contributions associated with spatial deformations and the potential term. In the present case, it is given by
\begin{equation}
\label{L-eff}
{\mathcal L}_{eff}
=
\frac12 M (\partial_t X)^2
+
\frac12 m (\partial_t \gamma)^2
+
a(\partial_t X)(\partial_t \gamma)
-
\frac12 \alpha(\partial_y X)^2
-
\frac12 \beta(\partial_y \gamma)^2
-
b(\partial_y X)(\partial_y \gamma)
-
\kappa\,\partial_y X
-
\chi\,\partial_y\gamma
-
V .
\end{equation}
All coefficients appearing in this Lagrangian density are explicitly defined in \hyperref[AppendixB]{Appendix B}, where their dependence on the function $K$ is given in detail. In general, these coefficients are functions of both $t$ and $y$. This formulation, in which the explicit expressions for the coefficients and their dependence on $K$ are left implicit, considerably simplifies the Lagrangian density and, to an even greater extent, the resulting equations of motion.
The effective Lagrangian density defined above provides the variational principle for the reduced dynamics of the kink front. Applying the Euler--Lagrange equations to this Lagrangian density yields two coupled equations of motion: one for the collective variable $X$, describing the position of the wall: 
\begin{eqnarray}
\label{eq-X}
& M\,\partial_t^2 X
+
a\,\partial_t^2\gamma
-
\alpha\,\partial_y^2 X
-
b\,\partial_y^2\gamma
+
(\partial_t M)\,\partial_t X
+
(\partial_t a)\,\partial_t\gamma
-
(\partial_y\alpha)\,\partial_y X
& \\ & \nonumber
-
(\partial_y b)\,\partial_y\gamma
-
\partial_y\kappa
-
\frac12 (\partial_X M)(\partial_t X)^2
-
\frac12 (\partial_X m)(\partial_t\gamma)^2
-
(\partial_X a)(\partial_t X)(\partial_t\gamma)
+
\frac12 (\partial_X \alpha)(\partial_y X)^2
+
\frac12 (\partial_X \beta)(\partial_y\gamma)^2
& \\ & 
+
(\partial_X b)(\partial_y X)(\partial_y\gamma)
+
(\partial_X\kappa)\partial_y X
+
(\partial_X\chi)\partial_y\gamma
+
\partial_X V
=0 , & \nonumber
\end{eqnarray}
and the second for the variable $\gamma$, describing the local thickness of the front:
\begin{eqnarray}
\label{eq-gamma}
& m\,\partial_t^2\gamma
+
a\,\partial_t^2 X
-
\beta\,\partial_y^2\gamma
-
b\,\partial_y^2 X
+
(\partial_t m)\,\partial_t\gamma
+
(\partial_t a)\,\partial_t X
-
(\partial_y\beta)\,\partial_y\gamma
-
(\partial_y b)\,\partial_y X
-
\partial_y\chi 
& \\ & \nonumber -
\frac12 (\partial_\gamma M)(\partial_t X)^2
-
\frac12 (\partial_\gamma m)(\partial_t\gamma)^2
-
(\partial_\gamma a)(\partial_t X)(\partial_t\gamma)
+
\frac12 (\partial_\gamma \alpha)(\partial_y X)^2
+
\frac12 (\partial_\gamma \beta)(\partial_y\gamma)^2
+
(\partial_\gamma b)(\partial_y X)(\partial_y\gamma)
& \\ &  +
(\partial_\gamma\kappa)\partial_y X
+
(\partial_\gamma\chi)\partial_y\gamma
+
\partial_\gamma V
=0. &  \nonumber
\end{eqnarray}
We now specify the forms of the function $K$ considered in this article. In the standard effective description, no additional correction to the local kink scale is introduced and one simply takes
\begin{equation}
\label{K-gr1}
K(y,X(t,y))
= 1.
\end{equation}
This choice corresponds to the usual kink Ansatz, in which the width of the front is controlled only by the collective variable $\gamma$.
In the second variant of the model, we allow the gravitational background to modify the local thickness of the kink. In this case, the function $K$ is chosen so as to incorporate the influence of the metric on the effective scale of the wall profile. Thus, the Ansatz is no longer purely flat-space-like, but contains an additional geometrical factor encoding the interaction between the kink front and the gravitating object
\begin{equation}
\label{K-gr2}
K(y,X(t,y))
=
\sqrt{
\frac{B(R)}
{1+F(R)\dfrac{y^2}{R^2}}
} , \qquad \qquad R^2=X^2(t,y)+y^2 .
\end{equation}
The motivation for introducing this particular correction factor, together with the reasoning behind its form and the underlying assumptions, is discussed in \hyperref[AppendixC]{Appendix C}.
We emphasize that, in this section, we derived a set of effective equations governing the dynamics of two degrees of freedom, $X(t,y)$ and $\gamma(t,y)$. Importantly, these equations provide a unified description of both the standard model, for which $K=1$, and the modified model, in which $K$ is a function of time and the transverse coordinate, $K=K(t,y)$. The differences between these two models are entirely encoded in the coefficients of the effective equations, which are generally functions of $t$ and $y$. Explicit expressions for these coefficients, together with their dependence on $K$, are provided in \hyperref[AppendixB]{Appendix B}. This formulation offers a flexible framework for exploring different functional forms of $K$ and, consequently, investigating a broader class of models within a single theoretical approach.

Note that the initial conditions used in our numerical comparisons are closely related to the collective-coordinate ansätze underlying the effective models. This choice is not merely a numerical convenience intended to suppress initial radiation, but follows naturally from the construction of the reduced descriptions. Each ansatz restricts the full field configuration to a particular family of profiles parameterized by a finite set of collective variables. Consequently, prescribing arbitrary initial field configurations would generally introduce degrees of freedom that are not represented within the corresponding effective model.
For this reason, we consider ansatz-consistent initial conditions to be the appropriate starting point for assessing the accuracy of each reduced description.
\FloatBarrier

\section{Numerical Results}
\label{sec4}
In this section, we compare the accuracy of the descriptions obtained using two effective models. The first model is defined by the function $K$ given in Eq. \eqref{K-gr1} and represents the standard model, whereas the modified model is defined by the function $K$ specified in Eq. \eqref{K-gr2}. In both cases, the general form of the effective equations is given by Eqs. \eqref{eq-X} and \eqref{eq-gamma}.
The results obtained from effective models are compared with those derived from the full field model described by Eq. \eqref{field-eq}.

\begin{figure}
    \centering
    \includegraphics[width=0.8\linewidth]{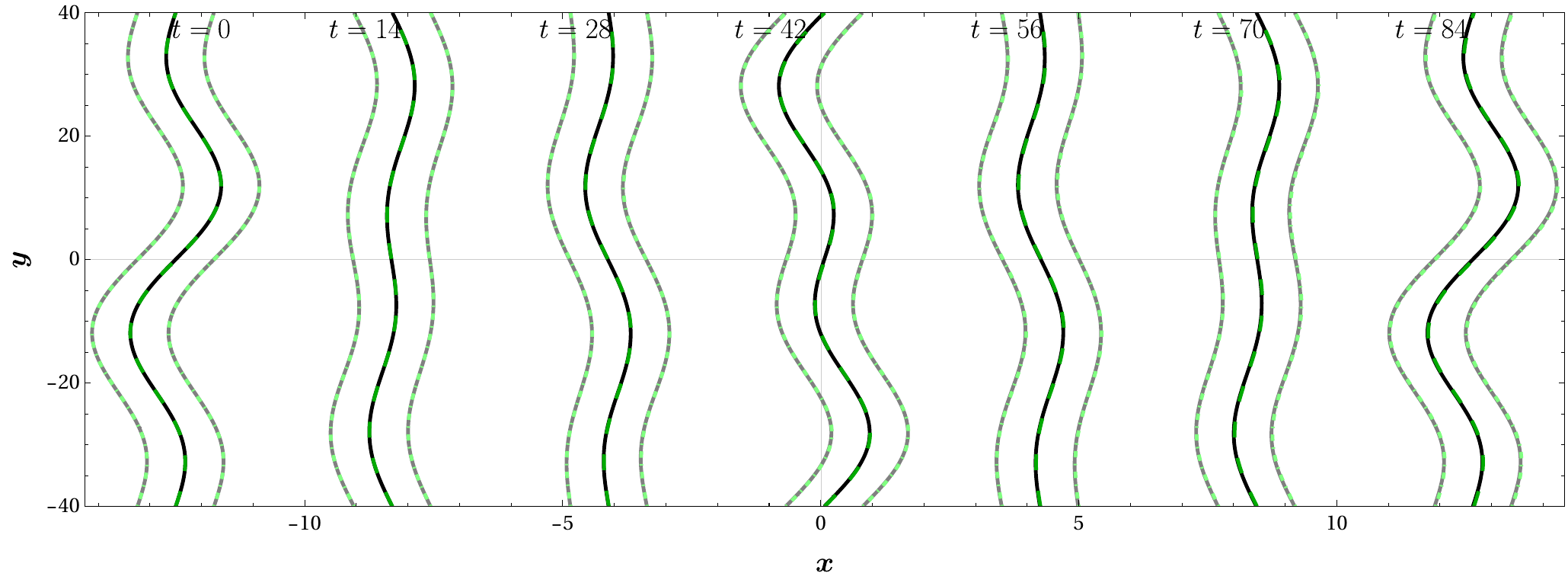}
    \caption{Evolution of the kink front in flat spacetime, $M_s = 0$. The front is initially deformed according to the formula $X(y,t=0) = X_0 + \lambda\sum_{n=1}^{N}\sin\left(\frac{2\pi n y}{L_{y}}\right)$, where $X_0 = -12.5$, $\lambda = 0.5$, and $N=2$. The initial velocity of the front, $v_0 = 0.3$, is directed along the $x$-axis. In the figure, the green dashed and light green dash-dotted lines represent the front obtained using the standard Ansatz. In this case ($M_s=0$), the modified Ansatz yields identical results. The solid black and gray lines represent the results obtained from the full field model \eqref{field-eq}. }
    \label{fig_01}
\end{figure}

The first test of the effective models was performed for $M_s=0$, corresponding to flat spacetime. In this case, the functions $K$ used in both models are identical. To introduce a nontrivial dynamical feature even in this simplified setting, we chose as the initial condition a front deformed by a sinusoidal function, and assigned it a nonzero velocity along the $x$-axis.
The evolution of the front in this case is shown in Fig. \ref{fig_01}.
To provide a clearer visualization of the kink-front evolution, the front is represented by three curves. In the effective model, the central dashed green curve indicates the position of the kink front, defined by $\phi=0$, while the two outer dash-dotted light-green curves correspond to $\phi=0.5$ (on the right) and $\phi=-0.5$ (on the left). This representation makes it possible to track not only the position and deformation of the front but also local variations in its thickness.
The figure shows the configurations of the kink front at intervals of 14 time units, starting from $t=0$ and continuing up to $t=84$.
For comparison, the corresponding results obtained from the full field model are shown using solid curves. The position of the front, $\phi=0$, is represented by a solid black curve, whereas the $\phi=\pm 0.5$ contours are indicated by solid gray curves. 
The agreement between the full field model and the effective description is excellent over the time interval considered here. Note that, owing to the excellent agreement between the solid gray and dashed/dash-dotted green curves, the gray curves appear as dashed. Their solid character becomes clearly visible in the subsequent figures, which correspond to gravitational sources of nonzero mass, where the solid gray and colored dashed curves separate.  It is also worth noting that the bending of the kink front is accompanied by a slight local increase in its thickness compared with the nearly straight segments of the front.

\begin{figure}[h!]
    \centering
    \subfloat{{\includegraphics[width=0.45\linewidth]{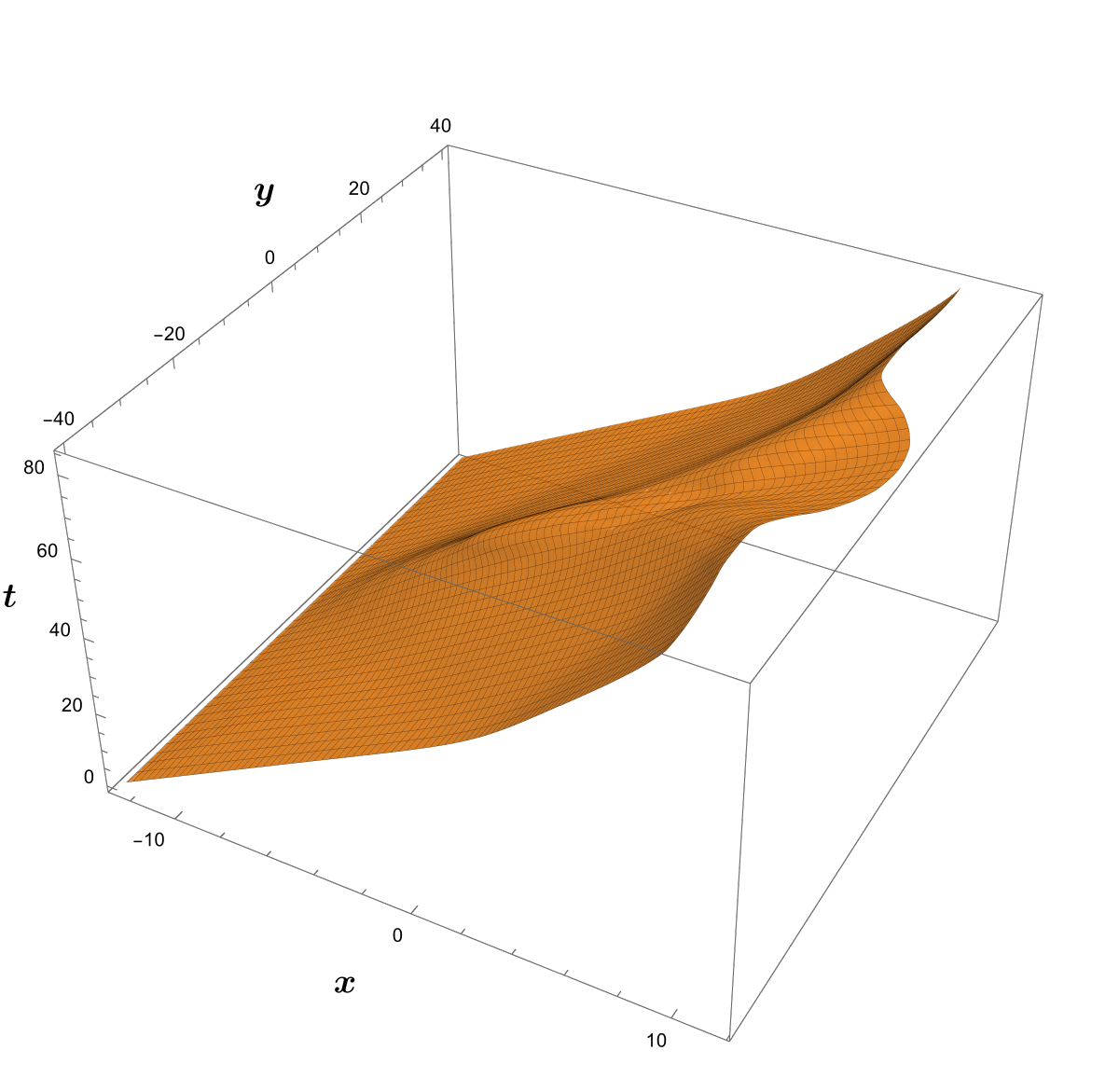}}}
    \quad
    \subfloat{{\includegraphics[width=0.45\linewidth]{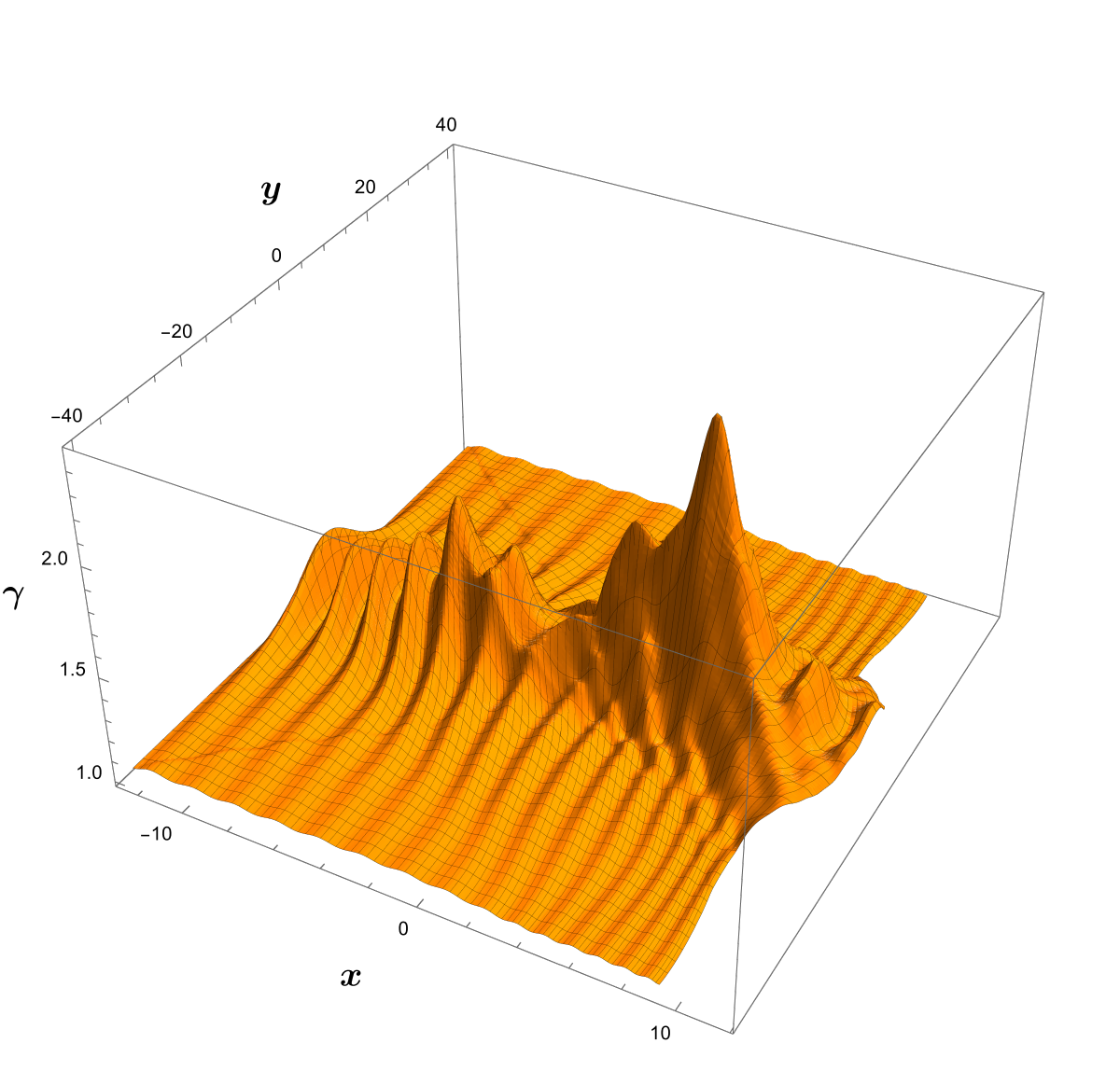}}}
    \caption{Results of the full field model \eqref{field-eq} for a star of mass $M_s = 1.5$ and radius $R_s=5$, with the initial front position $X_0 = -12.5$ and initial velocity $v_0 = 0.3$. Panel (a) shows the time evolution of the front position, defined as the line 
    of vanishing of the scalar field. Panel (b) presents the evolution of the dynamical variable $\gamma$.}
    \label{fig_02}
\end{figure}

\begin{figure}[h!]
    \centering
    \includegraphics[width=0.8\linewidth]{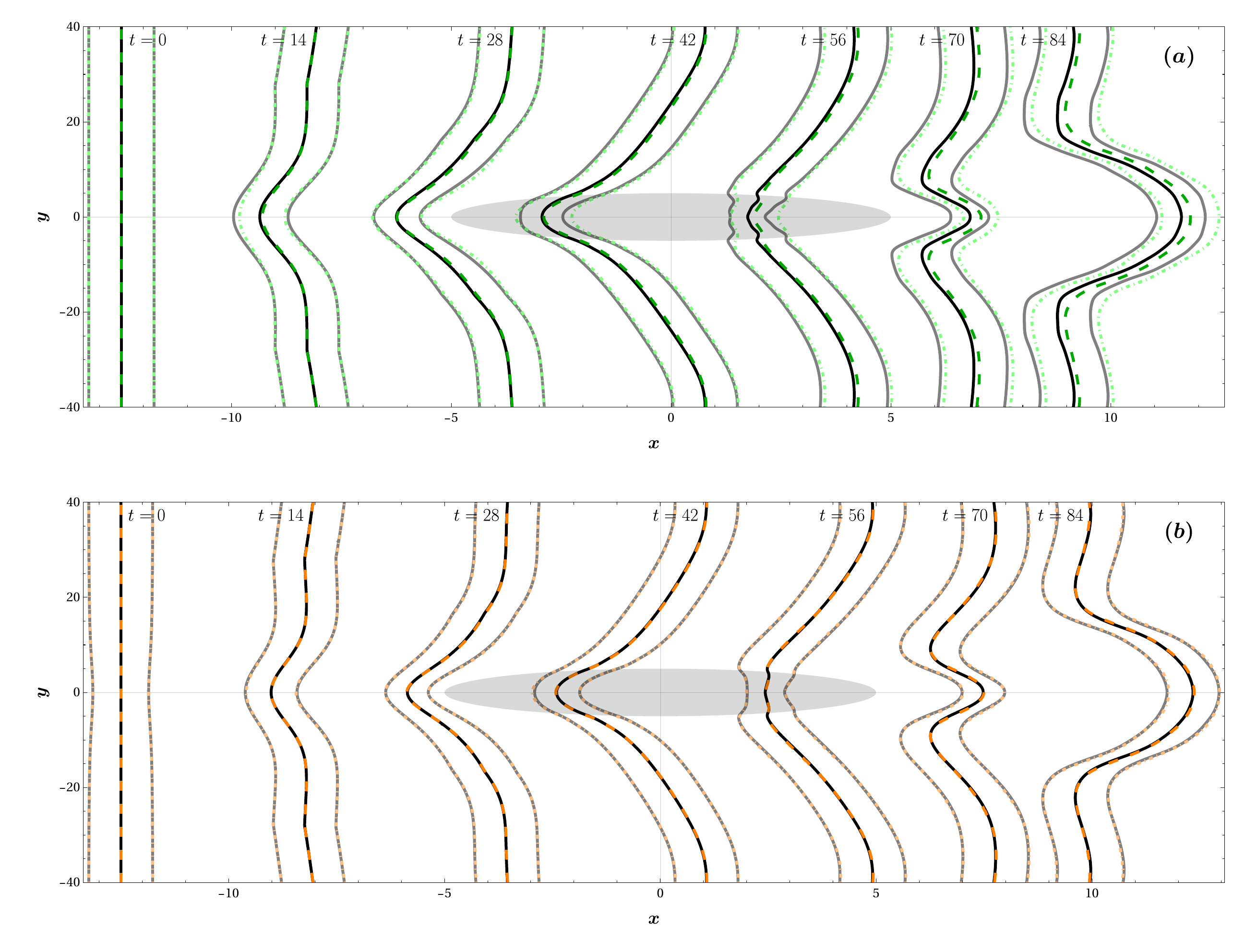}
    \caption{Evolution of the kink front in the gravitational field of a star with mass $M_s=1.5$ and radius $R_s=5$, for an initial front position $X_0=-12.5$ and initial velocity $v_0=0.3$. Panels (a) and (b) compare the full field results with the predictions of the standard and modified effective models, respectively. In both panels, the solid black curve represents the $\phi=0$ contour obtained from the full field model, while the solid gray curves correspond to $\phi=\pm 0.5$. The effective-model predictions are indicated by dashed  green and dash-dotted light green curves in panel (a) for the standard ansatz, and orange dashed and dash-dotted light orange in panel (b) for the modified ansatz, corresponding to $\phi=0$ and $\phi=\pm 0.5$, respectively.}
    \label{fig_03}
\end{figure}

\begin{figure}[h!]
    \centering
    \subfloat{{\includegraphics[width=0.45\linewidth]{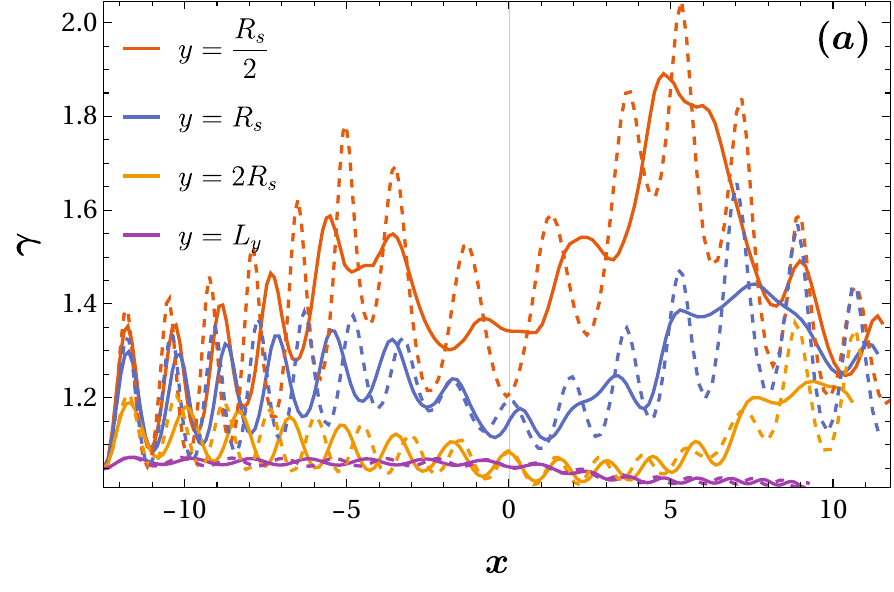}}}
    \quad
    \subfloat{{\includegraphics[width=0.45\linewidth]{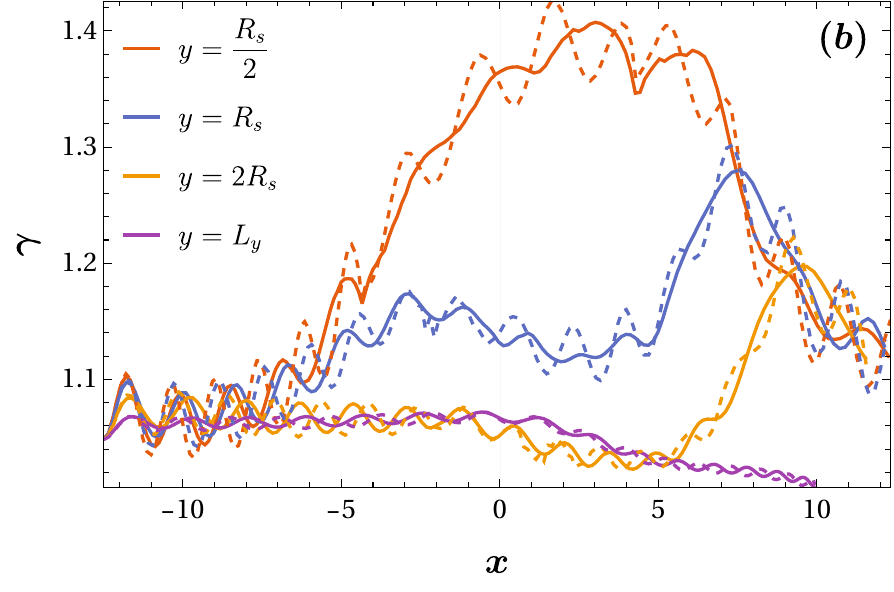}}}
    \caption{(a) Comparison of the dynamical variable $\gamma$ obtained from the standard effective model (dashed lines) with the corresponding results of the full field model (solid lines). The curves are shown for cross-sections located at distances $y=R_s/2$, $R_s$, $2R_s$, and $L_y$ from the symmetry axis. (b) Analogous comparison for the modified effective model, where the dashed curves represent its predictions and the solid curves denote the results of the full field description. The parameters are identical in both panels and coincide with those used in the previous figure: the stellar mass is $M_s = 1.5$ and radius $R_s=5$, the initial front position is $X_0 = -12.5$, and the initial velocity is $v_0 = 0.3$.}
    \label{fig_04}
\end{figure}

The remaining results concern cases in which the source of the gravitational  field has a nonzero mass. In these cases, the functions $K$ in the two models are different. Figure \ref{fig_02} illustrates, in a set of 3D plots, the interaction of the kink front with a source of mass $M_s=1.5$ and radius $R_s=5$ in the full field model. 
In this case, the front is initially straight and located at $X_0 = -12.5$, while its initial velocity is $v_0 = 0.3$ and is directed along the $x$-axis. Panel (a) shows the motion of the line of zeros of the scalar field. The axes indicate the spatial directions $x$ and $y$, as well as the time direction $t$. It can be seen that the front undergoes deformation during the evolution. Panel (b), in turn, shows how the thickness dependent parameter $\gamma$ of the front oscillates during the evolution. It is evident that these oscillations grow as the front enters the star region and also as it leaves it. 
A more detailed picture of the front dynamics, together with a comparison between the full field model and the effective models for the same source mass, is presented in Figs. \ref{fig_03} and \ref{fig_04}.

Figure \ref{fig_03} compares the evolution of the kink front obtained from the full field model with the predictions of the standard and modified effective models, shown in panels (a) and (b), respectively. Both panels correspond to the same physical configuration, with a gravitating star of mass $M_s=1.5$ and radius $R_s=5$, an initial kink position $X_0=-12.5$, and an initial velocity $v_0=0.3$.
In both panels, the full field results are represented by solid curves: the black curve indicates the position of the kink front, defined by $\phi=0$, while the gray curves correspond to the $\phi=\pm 0.5$ contours. In panel (a), the predictions of the standard effective model are shown by a dashed green curve for $\phi=0$ and dash-dotted light-green curves for $\phi=\pm 0.5$. The corresponding results of the modified effective model, presented in panel (b), are represented by dashed orange and dash-dotted light-orange curves, respectively. 
The times associated with the successive front configurations are indicated at the top of the figure. The shaded gray region at the center of each panel represents the gravitating object. Although the star is rotationally symmetric, it appears elongated along the $x$-axis because different scales are used for the horizontal and vertical axes. This choice enhances the visibility of the differences between the full field and effective-model predictions and is also adopted in the subsequent figures.
A comparison of the two panels reveals a clear difference in the accuracy of the effective descriptions. As the kink front enters the region occupied by the star, the standard effective model, shown in panel (a), begins to exhibit progressively larger deviations from the full field results. In particular, the front predicted by this model advances increasingly ahead of its full field counterpart as the evolution proceeds. In contrast, the modified effective model, illustrated in panel (b), maintains excellent agreement with the full field simulations throughout the time interval considered, including the stage after the front has passed through the star.
The overall evolution of the kink front also reveals certain features reminiscent of an antigravitational-type interaction. Interestingly, repulsive gravitational effects associated with domain walls were previously discussed in Ref. \cite{Ipser1984}, where the gravitational field generated by a domain wall was investigated by examining the motion of a test particle. In that case, the particle was found to accelerate away from the wall rather than toward it.

In the present study, the gravitational background is prescribed by a Schwarzschild-like metric, while the domain-wall front evolves in this fixed spacetime geometry. To clarify the physical mechanism underlying the observed deformation of the front, we examined the individual contributions to the equation of motion \eqref{eq-X}. The force associated with the gradient of the effective potential, $F_V=-\partial_X V$, and the force associated with the generalized stress of the domain-wall front, 
$F_{\mathrm{stress}}=
\alpha\partial_y^2 X
+(\partial_y\alpha)\partial_y X+\partial_y\kappa,$
are significantly larger in magnitude than the remaining contributions to the equation of motion. Moreover, as shown in \hyperref[AppendixE]{Appendix E}, $F_{\mathrm {stress}}$ dominates over $F_V$. In the central region of the front outside the star, these two forces act in opposite directions and therefore partially cancel each other out. While the former is attractive, the latter tends to displace the central part of the front away from the star. The dominance of the stress-related contribution, demonstrated in \hyperref[AppendixE]{Appendix E} 
under the approximations considered there, explains the deformation of the front resembling that produced by a repulsive interaction with the star.

A somewhat more challenging task is to compare the results of the original full field model with those of the effective models for the second dynamical variable, $\gamma$, which describes the inverse thickness of the front. At each time and transverse coordinate, the kink position is determined by linear interpolation of the zero crossing of the numerical configuration. With this position fixed, $\gamma$ is extracted from the kink profile in Eq. \eqref{kink}, with $\zeta$ defined in Eq. \eqref{zeta}, by applying the inverse hyperbolic tangent transformation and performing a weighted linear least-squares fit within the kink core.
In this case, we show how the parameter $\gamma$ varies with the position of the wall along the $x$-direction. Since different parts of the front interact differently with the gravitational field of the star, we consider four representative distances from its symmetry axis, which coincides with the $x$-axis. These distances are measured along the $y$-direction. A comparison of the variable $\gamma$ for different cross-sections is shown in Fig. \ref{fig_04}, where the orange curves correspond to $y=R_s/2$, the blue curves to $y=R_s$, the yellow curves to $y=2R_s$, and the violet curves to the boundary of the integration domain, $y=L_y$. Here, $R_s$ denotes the stellar radius. In both panels, solid lines represent the results obtained from the full field model \eqref{field-eq}, while dashed lines show the predictions of the effective models. Panel (a) presents the comparison for the standard effective model, whereas panel (b) shows the corresponding results for the modified effective model.
At the boundary of the integration domain, $y=L_y$ (violet curves), the oscillations of $\gamma$ are minimal, and both effective models agree well with the full field description. At $y=2R_s$ (yellow curves), oscillations become more noticeable and are initially reproduced reasonably well by both models, although the modified model maintains good agreement over a somewhat longer interval. Closer to the star, at $y=R_s$ (blue curves), the oscillations become considerably larger, and the agreement between the effective models and the full field results deteriorates. Nevertheless, the modified effective model performs noticeably better than the standard one. A similar tendency is observed at $y=R_s/2$ (orange curves), where the discrepancies are even more pronounced, although the modified model still provides a better approximation.
It is worth noting that, for $y=R_s/2$, the solid curves in panels (a) and (b) differ significantly. This difference arises because, although the same initial parameters, $v_0=0.3$ and $X_0=-12.5$, are used in both cases, the initial field configurations are slightly different. They are defined by Eqs. \eqref{wp-1a} and \eqref{wp-2}, with $K$ given by Eqs. \eqref{K-gr1} and \eqref{K-gr2}, respectively.

Another interesting feature is observed within the stellar region and in its immediate vicinity, where $\gamma$ exhibits a transient increase after the front has passed the center of the star. This behavior suggests a delayed dynamical response of the kink front to the local variation of the geometry inside the star. A useful physical analogy is that of a driven harmonic oscillator, whose response depends not only on the external forcing, represented here by the gravitational field, but also on the phase of the pre-existing oscillations when the forcing becomes strongest. Far from the star, at $y=L_y$, the gravitational interaction is sufficiently weak that this effect is absent, and the evolution of $\gamma$ is instead characterized by a slow decrease accompanied by relatively regular, small-amplitude oscillations.
Overall, the modified effective model provides a more accurate description of the front thickness dynamics than the standard effective model, particularly in regions where the gravitational interaction is stronger. This conclusion remains valid despite the different vertical scales used in panels (a) and (b), which visually accentuate the deviations in the modified model.

\begin{figure}[h!]
    \centering
    \includegraphics[width=0.45\linewidth]{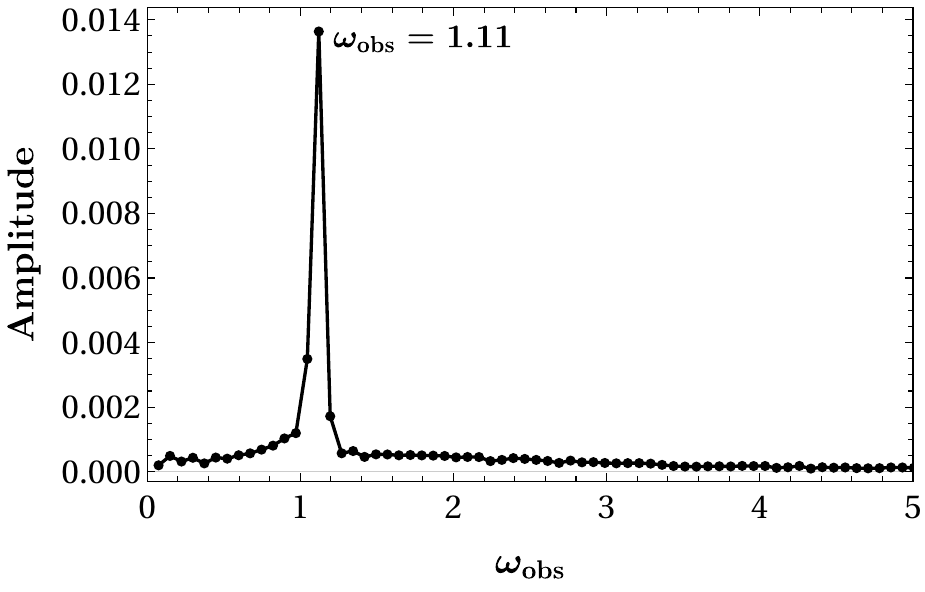}
    \caption{Fourier spectrum of the domain-wall thickness oscillations obtained from the full field model for the peripheral section of the front at $y=L_y$. The analysis was restricted to the initial stage of the evolution, before the front reached $X=0$. The spectrum exhibits a pronounced peak at $\omega_{\mathrm{obs}}=1.11$, corresponding to the dominant oscillation frequency measured with respect to the coordinate time. The calculations were performed using the initial conditions associated with the modified effective model. The stellar mass and radius are $M_s=1.5$ and $R_s=5$, respectively, while the initial front position and velocity are $X_0=-12.5$ and $v_0=0.3$.}
    \label{fig_05}
\end{figure}

The results obtained from the full field model, presented in Fig. \ref{fig_04}, also reveal oscillations in the thickness of the domain-wall front. To better understand the physical origin of these oscillations and determine whether they can be associated with the excitation of the kink's internal mode, we examined their frequency in more detail. To this end, we focused on the region of the domain wall least affected by the gravitational field, where the propagation velocity remains nearly constant throughout the evolution (purple curve in Fig. \ref{fig_04}). The Fourier analysis was restricted to the initial stage of the evolution, before the front position reached $X=0$. The resulting Fourier spectrum shown in Fig.~\ref{fig_05} exhibits a pronounced peak at $\omega_{\mathrm{obs}}=1.11$, which we identify as the dominant frequency of the thickness oscillations measured with respect to the coordinate time $t$.
To compare this result with the theoretical frequency of the internal mode of a $\phi^4$ kink, both kinematic and gravitational time-dilation effects must be taken into account
\begin{equation}
\label{eq1-omega-int}
\omega_{\mathrm{obs}} \approx
\omega_{\mathrm{int}}\sqrt{A(r)}\sqrt{1-v_{\mathrm{loc}}^2}.
\end{equation}
here $v_{\mathrm{loc}}$ denotes the velocity measured by a local static
observer. The factor $\sqrt{A(r)}$ accounts for gravitational time
dilation, while $\sqrt{1-v_{\mathrm{loc}}^2}$ represents the
Lorentz time-dilation factor.
The estimate of this quantity assumes that the gravitational background varies slowly across the kink width and that the front motion and local geometry change sufficiently slowly over an internal-mode oscillation period. It also neglects possible intrinsic frequency shifts caused by front curvature, spatial gradients of the metric, and coupling between the translational and width degrees of freedom. Consequently, the expression should be regarded as a leading-order kinematic and gravitational estimate rather than an exact prediction for the width oscillations. Since we consider oscillations during the initial stage of motion and, moreover, in a cross-section far from the center of the star, we approximate the coordinate velocity of the front by its initial value $v_0$. 
To determine the local velocity $v_{\mathrm{loc}}$, we consider
the motion of the domain-wall front along the $x$-direction
at a fixed value of $y$. Setting $dy=0$ in the spacetime
metric \eqref{ds2-dim2}, we obtain the local spatial distance $dl$ and the
proper time $dt_{\mathrm{loc}}$ measured by a local static
observer,
\begin{equation}
dl=\sqrt{1+\frac{X^2}{r^2}F(r)}\,|dx|,
\qquad
dt_{\mathrm{loc}}=\sqrt{A(r)}\,dt,
\end{equation}
where the metric coefficients are evaluated at the front
position $x=X(t,y)$, with $r=\sqrt{X^2+y^2}$.
Consequently, the squared local velocity of the front
is given by
\begin{equation}
v_{\mathrm{loc}}^2=
\left(\frac{dl}{dt_{\mathrm{loc}}}\right)^2
=
\frac{1}{A(r)}
\left[1+\frac{X^2}{r^2}F(r)\right]
\left(\frac{\partial X}{\partial t}\right)^2.
\end{equation}
Using $F(r)=B(r)-1$ and approximating the coordinate
velocity of the front by its initial value $v_0$, we obtain
\begin{equation}
v_{\mathrm{loc}}^2\simeq
\frac{1}{A(r)}
\left[
1+\left(B(r)-1\right)
\frac{X^2}{X^2+y^2}
\right]v_0^2.
\end{equation}
Substituting this expression into Eq.~\eqref{eq1-omega-int},
we obtain the following estimate of the intrinsic frequency
of the kink's internal mode,
\begin{equation}
\label{eq-omega-int}
\omega_{\mathrm{int}}
\simeq
\frac{\omega_{\mathrm{obs}}}
{\sqrt{
A(r)-
\left[
1+\left(B(r)-1\right)
\frac{X^2}{X^2+y^2}
\right]v_0^2
}}.
\end{equation}
Consistent with the approximations 
introduced above, we evaluate this expression at $y=L_y$ 
and $X=x_0=-12.5$, corresponding to the initial position 
of the selected peripheral section of the front.
Applying this correction to the observed frequency yields 
$\omega_{\mathrm{int}}\approx 1.21$, in very good agreement 
with the theoretical rest-frame frequency of the internal 
mode of the $\phi^4$ kink, 
$\omega_{\mathrm{int}}=\sqrt{3/2}\approx 1.22$. 
This agreement supports the interpretation of the observed 
thickness oscillations as an excitation of the kink's 
internal mode. A similar analysis of the central region 
of the front would be considerably more challenging due 
to the substantial variations in its propagation velocity, 
the pronounced dynamical changes in its thickness, and 
the significantly less regular character of the observed 
oscillations.

\begin{figure}[h!]
    \centering
    \includegraphics[width=0.8\linewidth]{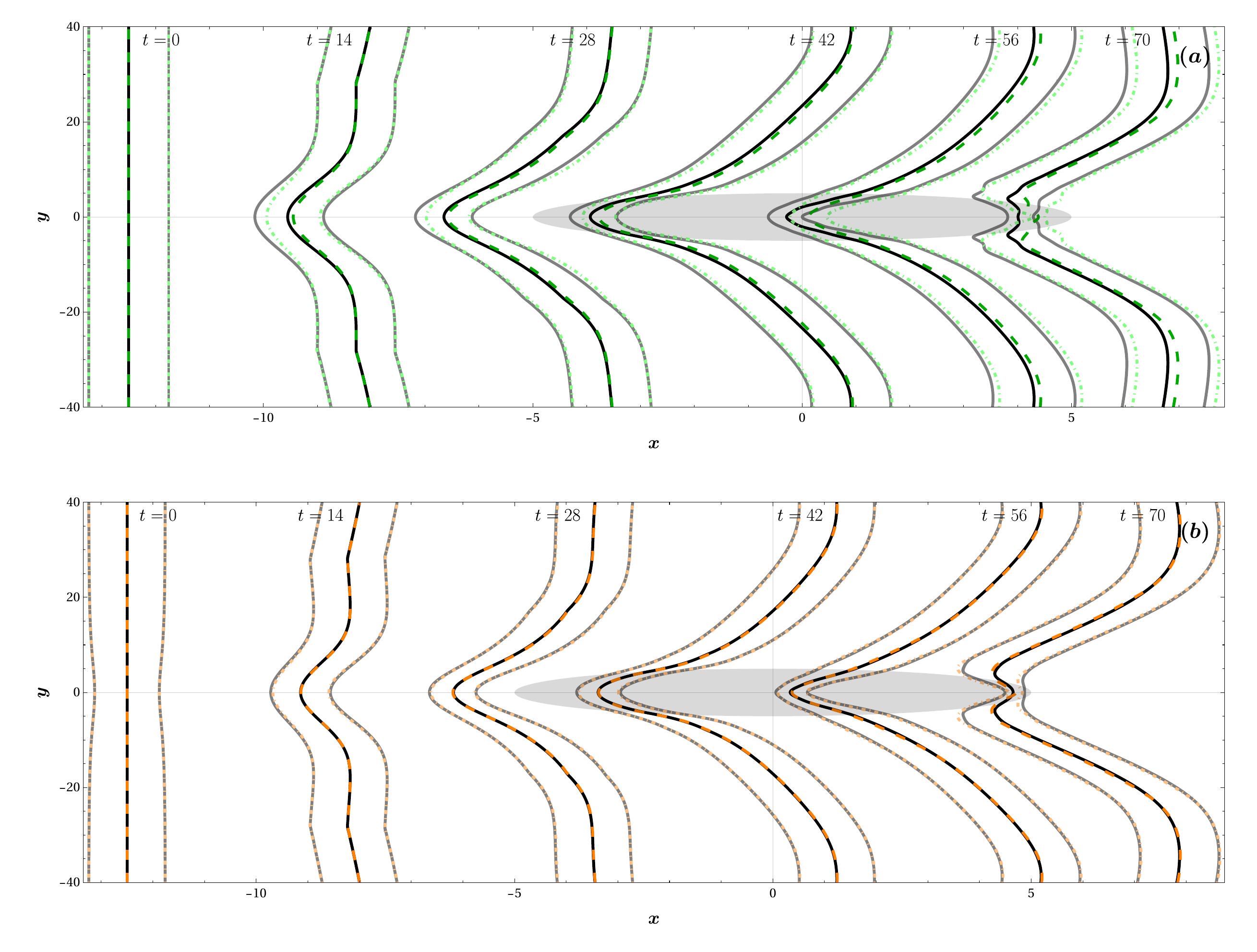}
    \caption{Evolution of the kink front in the gravitational field of a star with mass $M_s=1.8$ and radius $R_s=5$, for an initial front position $X_0=-12.5$ and initial velocity $v_0=0.3$. Panels (a) and (b) compare the full field results with the predictions of the standard and modified effective models, respectively. In both panels, the solid black curve represents the $\phi=0$ contour obtained from the full field model, while the solid gray curves correspond to $\phi=\pm 0.5$. The effective-model predictions are shown by dashed green curve for $\phi=0$ and dash-dotted light green for $\phi=\pm 0.5$ in panel (a), corresponding to the standard effective model, and dashed orange for $\phi=0$ and dash-dotted light orange for $\phi=\pm 0.5$ in panel (b), corresponding to the modified effective model.}
    \label{fig_06}
\end{figure}

The differences in the predictive accuracy of the two effective descriptions become increasingly apparent as the mass of the gravitating object increases. Figure \ref{fig_06} illustrates this effect for a star of mass $M_s=1.8$ and radius $R_s=5$, with the kink front initially located at $X_0=-12.5$ and propagating with velocity $v_0=0.3$. The upper panel (a) compares the full field results with the standard effective model, while the lower panel (b) presents the corresponding comparison for the modified effective model.
In both panels, the full field evolution is represented by a solid black curve for $\phi=0$ and two solid gray curves for $\phi=\pm 0.5$. The predictions of the standard effective model in panel (a) are indicated by dashed green and dash-dotted light-green curves, whereas the modified effective model in panel (b) is represented by dashed orange and dash-dotted light-orange curves, corresponding to the same field values.
The comparison reveals that increasing the stellar mass leads to a substantial deterioration in the accuracy of the standard effective description. Although this model reproduces the overall curvature of the kink front reasonably well, it considerably overestimates its propagation along the $x$-direction. The resulting discrepancy becomes particularly pronounced as the front traverses the stellar region and continues to grow after it has passed through the star. For instance, at $t=56$, the $\phi=-0.5$ contour predicted by the standard effective model intersects the $\phi=0$ contour obtained from the full field simulation, clearly illustrating the magnitude of the accumulated deviation.
In marked contrast, the modified effective model shown in panel (b) closely follows the full field evolution throughout the entire time interval considered. The agreement remains excellent even during the interaction with the star and at later stages of the front propagation. This comparison provides further evidence that the modified effective description offers a substantially more accurate representation of kink-front dynamics, particularly when the gravitational interaction becomes stronger.
As in the previous figure, we observe a deformation of the front away from the gravitating object.

\begin{figure}[h!]
    \centering
    \subfloat{{\includegraphics[width=0.45\linewidth]{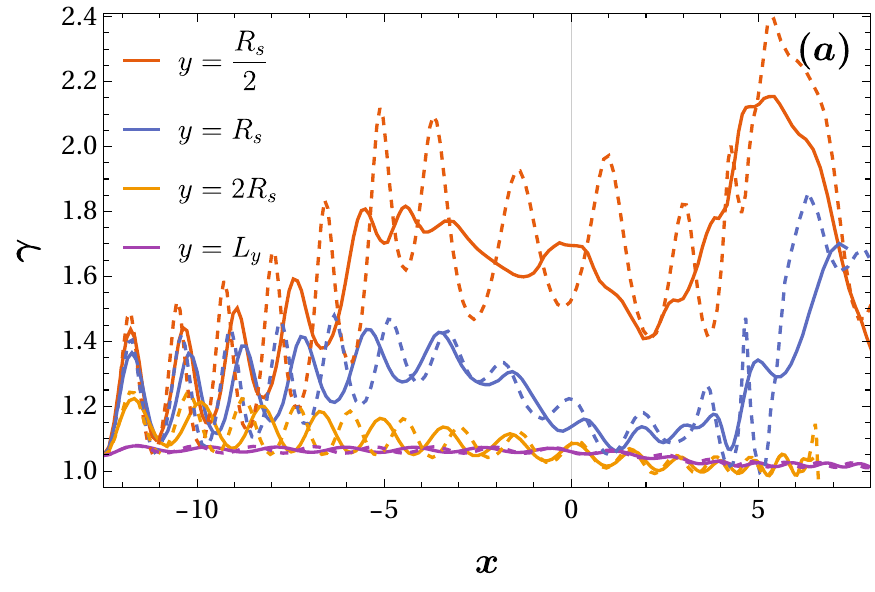}}}
    \quad
    \subfloat{{\includegraphics[width=0.45\linewidth]{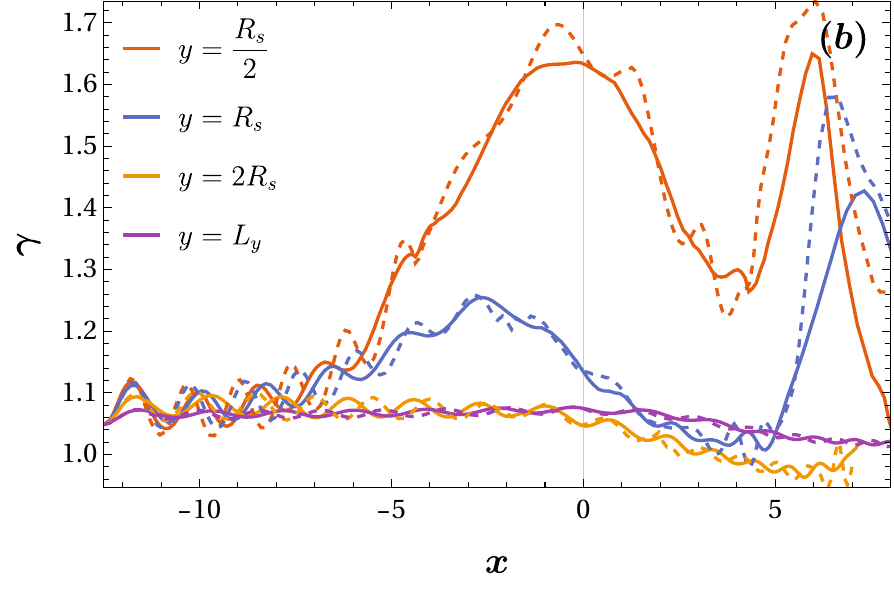}}}
    \caption{(a) Evolution of the dynamical variable $\gamma$ predicted by the standard effective model (dashed curves) and by the full field model (solid curves) for cross-sections at $y=R_s/2$, $R_s$, $2R_s$, and $L_y$. (b) The same comparison for the modified effective model, with dashed lines denoting the reduced-model results and solid lines the full field ones. In both panels, the stellar mass is $M_s = 1.8$ and radius $R_s=5$, while the initial position and velocity of the kink front are $X_0 = -12.5$ and $v_0 = 0.3$, respectively.}
    \label{fig_07}
\end{figure}

An even more pronounced difference between the accuracy of the standard and modified effective models is observed for the dynamical variable $\gamma$, which is related to the thickness of the kink front. Figure \ref{fig_07} shows the evolution of $\gamma$ for the initial conditions $X_0 = -12.5$ and $v_0 = 0.3$, and for a stellar mass $M_s=1.8$ and radius $R_s=5$. As in Fig. \ref{fig_04}, the analysis is performed along cross-sections parallel to the symmetry axis passing through the center of the star and oriented along the $x$ direction.
The colors correspond to different values of the transverse coordinate $y$: violet denotes the cross-section at $y=L_y$, yellow at $y=2R_s$, blue at $y=R_s$, and orange at $y=R_s/2$. 
Here, as before, $R_s$ denotes the stellar radius. Solid lines represent the results obtained from the full field model, whereas dashed lines show the predictions of the effective models. Panel (a) compares the full field results with those of the standard effective model, while panel (b) presents the corresponding comparison for the modified effective model. 
For both effective models, the agreement with the full field description is very good in the region where the gravitational field is weak, i.e. for $y=L_y$ (violet curves). For the cross-section at $y=2R_s$ (yellow curves), oscillations of the front thickness become more pronounced and are reproduced less accurately by both effective models. Nevertheless, the modified model shown in panel (b) follows the corresponding solid curve somewhat more closely than the standard model presented in panel (a).
For $y=R_s$ (blue curves), the advantage of the modified effective model becomes  more evident. Its prediction in panel (b) agrees significantly better with the result of the full field model than does the standard effective model in panel (a). It should be noted that the solid curves in the two panels are not exactly identical. This is a consequence of the different Ansätze used in the two approaches, which lead to slightly different kink-front profiles, although $X_0$ and $v_0$ are identical.
The final cross-section corresponds to $y=R_s/2$ and is represented by the orange curves. In this case, the standard effective model shown in panel (a) deviates substantially from the full field  result. In contrast, the prediction of the modified effective model presented in panel (b) remains relatively close to the corresponding field curve.
It is worth noting that the results of the modified effective model show better agreement with the full field model than those of the standard effective model, despite the different scales used for the vertical axes (the scale in the right panel slightly exaggerates the existing deviations).

In summary, we have systematically investigated the influence of the stellar mass on the evolution of the kink front and on the accuracy of both the standard and modified effective models. Our analysis covers stellar masses ranging from $M_s=0$ to $M_s=2$ (see \hyperref[AppendixD]{Appendix D} for $M_s=2$). We have also examined how the initial velocity affects the subsequent dynamics of the front, considering values in the range $0.3\leq v_0\leq 0.65$. Similarly, the dependence on the stellar radius has been explored for $5\leq R_s\leq 10$.
Throughout the parameter ranges investigated, the modified effective model consistently provides a more accurate description of the full field dynamics than the standard effective model. The only exception is the case $M_s=0$, for which the two effective descriptions coincide. Additional numerical results illustrating these findings are presented in \hyperref[AppendixD]{Appendix D} for readers interested in a more detailed comparison.

\section{Conclusions and Future Challenges}
\label{sec5}
{In this work, we have investigated the dynamics of a planar domain wall propagating in a nontrivial gravitational background generated by a finite-size, constant-density star-like object. The analysis was performed within a $2+1$-dimensional toy model, in which the scalar field evolves on a fixed Schwarzschild-like background and the backreaction of the wall on the geometry is neglected. The full field description was complemented by two reduced models formulated in terms of collective variables describing the position of the wall and its local thickness. In the standard construction, the kink profile retains its flat-space form, whereas in the modified approach an additional geometry-dependent factor $K$ is incorporated directly into the ansatz. This modification turns out to be essential for obtaining an accurate reduced description when the gravitational field becomes sufficiently strong.}

The numerical results show that the effective description reproduces the motion of the kink front remarkably well over a broad range of parameters. In flat spacetime, both effective models coincide and agree almost perfectly with the full field evolution. Once the gravitational source is introduced, clear differences between the two reduced approaches emerge. The standard model generally captures the deformation and curvature of the front, but tends to overestimate its propagation velocity, with the discrepancy becoming more pronounced for larger stellar masses. The modified effective model provides a substantially better description and, in the cases considered, remains very close to the full field solution even after the front has crossed the stellar region.

An interesting feature of the domain-wall evolution is the apparent outward bending of the front as it approaches and passes through the gravitating object, which may resemble a repulsive gravitational interaction. It is worth recalling that repulsive gravitational effects associated with domain walls were previously discussed in Ref. \cite{Ipser1984}, where the gravitational field generated by a domain wall was shown to accelerate test particles away from it. In the present study, however, the physical situation is fundamentally different: the domain wall evolves in a prescribed Schwarzschild-like gravitational background, without contributing to the spacetime geometry. To clarify the origin of the observed deformation, we analyzed the coefficients of the effective Lagrangian and the corresponding equations of motion within the modified effective model.  {This analysis identified two dominant contributions to the equation of motion: the force associated with the gradient of the effective potential, $F_V$, and the force associated with the generalized stress of the domain-wall front, $F_{\mathrm{stress}}$. As demonstrated in \hyperref[AppendixE]{Appendix E}, the observed apparent repulsion does not originate from a genuinely repulsive gravitational interaction but rather from the generalized stress induced in the domain-wall front by the curved spacetime geometry. The corresponding force acts in the opposite direction to the attractive force associated with the effective potential. In the central region of the front outside the star, the stress-induced force dominates over the potential force, leading to a deformation of the front resembling that produced by a repulsive interaction with the star.}

The dynamics of the width-related variable $\gamma$ provides an even more sensitive probe of the interaction with the background geometry. The comparison with the full field model shows that the modified ansatz reproduces the evolution of $\gamma$ significantly better than the standard one, particularly in the regions passing through or close to the star.  The full field results additionally reveal oscillations whose characteristic frequency is close to that of the discrete internal mode of the $\phi^4$ kink. Moreover, after the front passes through the central region of the star, transient variations of $\gamma$ are observed in the stellar region and its vicinity. These changes, which may take the form of either temporary increases or decreases, appear to have a genuinely dynamical origin and to develop over a longer time scale than the immediate response of the front to the local geometry. Far from the star, this effect disappears and is replaced by a much slower variation of $\gamma$, suggesting that the width dynamics contains both excitation of the internal mode and more gradual kinematical effects.

Several natural extensions of the present study remain open. The most direct one is to move from the present $2+1$-dimensional toy model to a genuine $3+1$-dimensional description, where the kink front is replaced by a two-dimensional domain-wall surface (i.e., a shell) evolving in three-dimensional space. Such a formulation would allow one to study not only longitudinal deformation and local thickness variations, but also genuinely two-dimensional bending, focusing, and mode propagation along the wall. Another important direction would be to relax the fixed-background approximation and include the gravitational backreaction of the wall, thereby allowing the geometry and the scalar configuration to evolve self-consistently in the
form of a genuinely coupled model~\cite{floyd}. More realistic stellar models, including nonuniform density profiles, as well as curved, finite, or closed domain walls, would provide further tests of the robustness of the effects identified here. Finally, the observed excitation of the width degree of freedom suggests that a more refined effective theory, possibly involving additional collective coordinates associated with internal or shape modes, may be required to describe the full dynamical response of the wall in strongly inhomogeneous gravitational backgrounds.

\section*{Acknowledgments}
This work was supported by the National Science Centre, Poland, grant number 2026/60/C/ST2/00192 (JG).

\FloatBarrier

\appendix
\section{Appendix}
\label{AppendixA}

\begin{figure}[h!]
    \centering
    \subfloat{{\includegraphics[height=4.5cm]{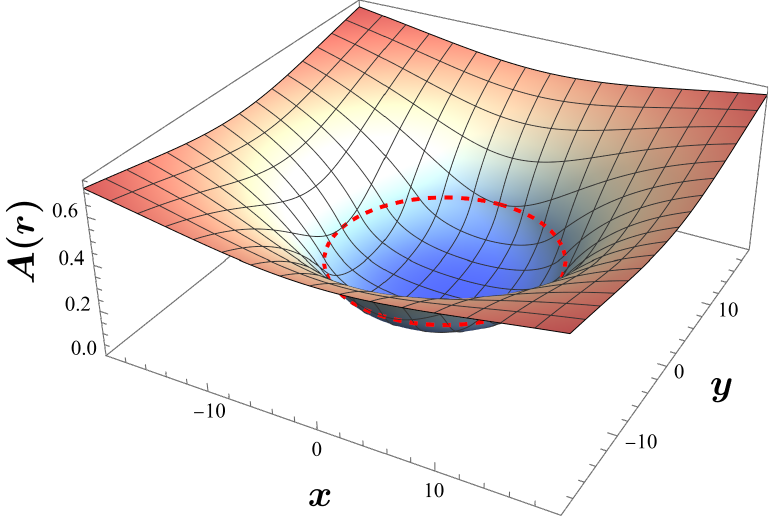}}}
    \qquad
    \subfloat{{\includegraphics[height=4.5cm]{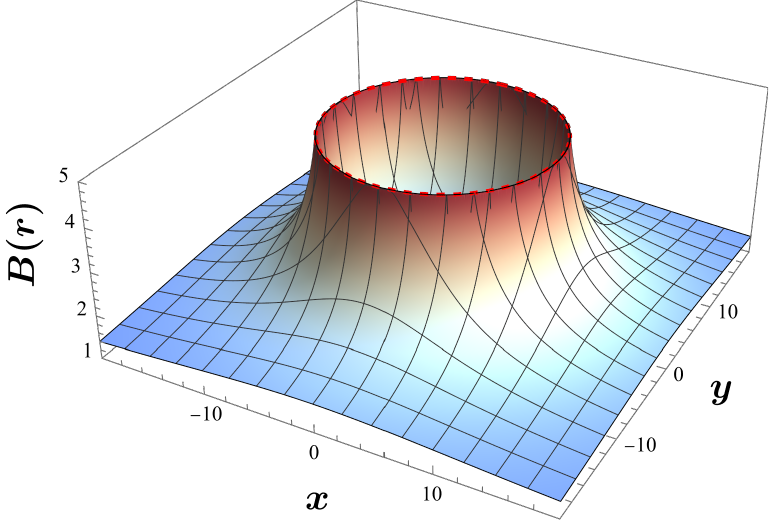}}}
    \qquad
    \subfloat{{\includegraphics[height=4.5cm]{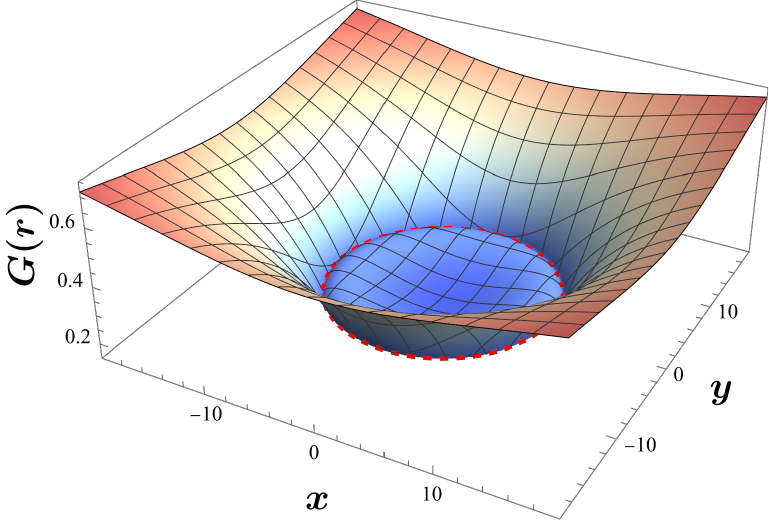}}}
    \caption{Function $A(r)$ defining the time component of the metric, and $B(r)$, $G(r)$ defining the space components of the metric for $M_s=4$ and $R_s=10$. The red dashed line represents the radius of the star.}
    \label{fig_08}
\end{figure}

\setcounter{equation}{0}
\renewcommand{\theequation}{\thesection\arabic{equation}}
\renewcommand{\theHequation}{\thesection\arabic{equation}}
The form of the functions defining the temporal component of the metric $A(r)$, and of the functions $B(r)$ and $G(r)$ determining the spatial part in the case of the Schwarzschild metric in a spacetime containing a constant-density neutron-star object are presented in Fig.~\ref{fig_08}.

In the simulations in order to eliminate singularities that arise at the stellar surface $r=R_s$ in the derivatives of the functions $A$, $F$, and $G$, the step functions are smoothed using hyperbolic tangent functions according to
\begin{equation}
\Theta(r-R_s) \rightarrow \frac{1}{2}\left[\tanh(a(r-R_s))+1\right],
\end{equation}
and
\begin{equation}
\Theta(R_s-r) \rightarrow \frac{1}{2}\left[\tanh(a(R_s-r))+1\right],
\end{equation}
where $a=50$.
The following Figure \ref{fig_09} compares the resulting forms of the functions $A$, $F$, and $G$. The expressions involving the original step functions $\Theta(r-R_s)$ and $\Theta(R_s-r)$ are represented by solid black lines, whereas the smoothed expressions based on $\tanh(a(r-R_s))$ and $\tanh(a(R_s-r))$ are shown as dashed orange curves. The gray region indicates the area occupied by the star.
As can be observed, the agreement between the two approaches is very good, confirming that the smoothing procedure provides an accurate numerical approximation while avoiding the singular behavior 
on the surface of the object serving as the source of the gravitational field.

\begin{figure}
    \centering
    \includegraphics[width=\linewidth]{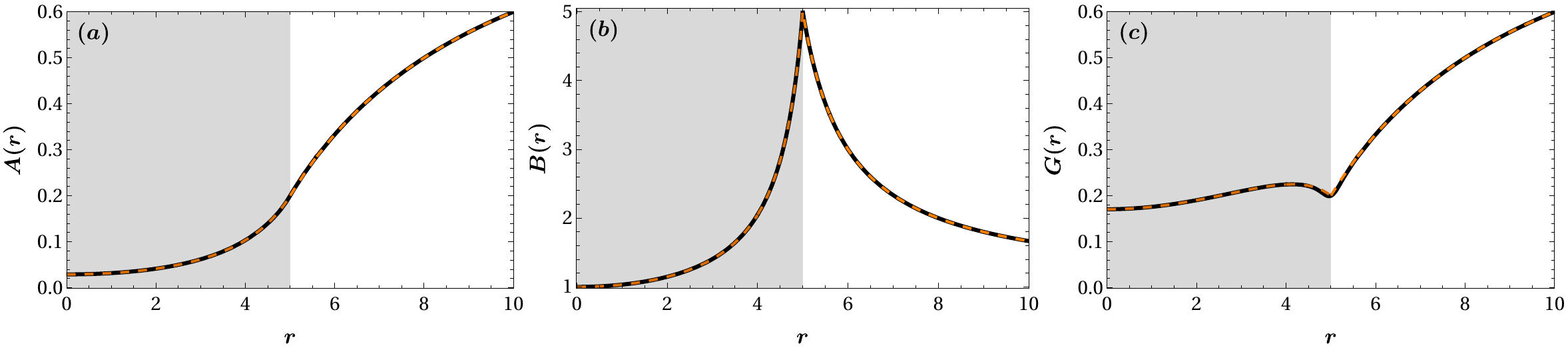}
    \caption{Comparison of the functions defining the metric using the step-function representation (solid black line) and the approximation based on hyperbolic tangent functions (dashed orange line). In the figure, we set $R_s=5$, $a=50$ and $M_s=2$.}
    \label{fig_09}
\end{figure}

\section{Appendix}
\label{AppendixB}
\setcounter{equation}{0}
In this appendix we collect the explicit definitions of the coefficients appearing in the effective Lagrangian density \eqref{L-eff}. These coefficients are obtained by substituting the collective-coordinate ansatz \eqref{zeta} into the energy functional \eqref{E-zeta} and by integrating over the transverse coordinate $x$. In this way, all dependence on the original scalar-field configuration is encoded in a finite set of functions entering the reduced description. In the formulas below, in order to keep the notation compact, we introduce the auxiliary quantity $\mathcal{N}$. This notation allows us to write the effective coefficients in a more concise form and to avoid repeating the same metric-dependent factors in each expression
\begin{equation}
\label{N}
\mathcal{N}=
\frac{\partial_X K}{K}\,\zeta
-
\frac{1}{\sqrt{2}}K\gamma .
\end{equation}
The coefficients $M$, $m$ and $a$ determine the kinetic part of the effective model. More precisely, $M$ is the effective mass associated with the motion of the wall position $X$, $m$ is the effective mass corresponding to variations of the local width related parameter $\gamma$, while $a$ describes the mixed kinetic coupling between these two collective degrees of freedom
\begin{equation}
\label{M}
M
=
\int_{-\infty}^{\infty}
\sqrt{\frac{B}{A}}\,
\operatorname{sech}^4\zeta\,
\mathcal{N}^2
\,dx ,
\end{equation}
\begin{equation}
\label{m}
m
=
\int_{-\infty}^{\infty}
\sqrt{\frac{B}{A}}\,
\operatorname{sech}^4\zeta\,
\frac{\zeta^2}{\gamma^2}
\,dx ,
\end{equation}
\begin{equation}
\label{a}
a
=
\int_{-\infty}^{\infty}
\sqrt{\frac{B}{A}}\,
\operatorname{sech}^4\zeta\,
\frac{\zeta \mathcal{N}}{\gamma}
\,dx .
\end{equation}
The coefficients $\alpha$, $\beta$ and $b$ describe the energetic cost of spatial deformations of the wall along the $y$ direction. The coefficient $\alpha$ is associated with bending of the line of zeros of the scalar field, whereas $\beta$ corresponds to spatial variations of the kink thickness. The coefficient $b$ represents the mixed elastic coupling between the deformation of the wall position and the variation of its local width
\begin{equation}
\label{alpha}
\alpha
=
\int_{-\infty}^{\infty}
\sqrt{\frac{A}{B}}\,
\operatorname{sech}^4\zeta\,
\frac{Bx^2+y^2}{r^2}
\,\mathcal{N}^2
\,dx ,
\end{equation}
\begin{equation}
\label{beta}
\beta
=
\int_{-\infty}^{\infty}
\sqrt{\frac{A}{B}}\,
\operatorname{sech}^4\zeta\,
\frac{Bx^2+y^2}{r^2}
\frac{\zeta^2}{\gamma^2}
\,dx ,
\end{equation}
\begin{equation}
\label{b}
b
=
\int_{-\infty}^{\infty}
\sqrt{\frac{A}{B}}\,
\operatorname{sech}^4\zeta\,
\frac{Bx^2+y^2}{r^2}
\frac{\zeta \mathcal{N}}{\gamma}
\,dx .
\end{equation}
In addition, the effective energy contains terms linear in the spatial derivatives of the collective variables. These terms are described by the coefficients $\kappa$ and $\chi$. They arise from the nontrivial geometry of the background and from the fact that, in general, the gravitational field breaks the translational symmetry of the flat-space kink configuration
\begin{equation}
\label{kappa}
\kappa
=
\int_{-\infty}^{\infty}
\sqrt{\frac{A}{B}}\,
\operatorname{sech}^4\zeta\,
\mathcal{N}
\left[
\frac{Bx^2+y^2}{r^2}\frac{\partial_y K}{K}\zeta
-
\frac{1}{\sqrt2} F \, \frac{xy}{r^2}K\gamma
\right]dx ,
\end{equation}
\begin{equation}
\label{chi}
\chi
=
\int_{-\infty}^{\infty}
\sqrt{\frac{A}{B}}\,
\operatorname{sech}^4\zeta
\left[
\frac{Bx^2+y^2}{r^2}
\frac{\partial_y K}{K}
\frac{\zeta^2}{\gamma}
-
\frac{1}{\sqrt2} F \, \frac{xy}{r^2}K\zeta
\right]dx .
\end{equation}
Finally, the coefficient $V$ denotes the effective potential, which contains the contribution of the static gradient and potential energy of the scalar field in the curved background
\begin{equation}
\label{V-eff}
V
=
\int_{-\infty}^{\infty}
\sqrt{\frac{A}{B}}\,
\operatorname{sech}^4\zeta
\Bigg[
\frac{K^2\gamma^2}{4}\frac{x^2+By^2}{r^2}
+
\frac12
\frac{Bx^2+y^2}{r^2}
\left(\frac{\partial_y K}{K}\right)^2\zeta^2
-
\frac{1}{\sqrt2} F \, \frac{xy}{r^2}
\gamma\,\partial_y K\,\zeta
+
\frac{B}{4}
\Bigg]
dx .
\end{equation}
All the coefficients listed above are functions of the collective variables $X$ and $\gamma$ and, in general, may also depend explicitly on the coordinate $y$. Their precise form depends on the choice of the function $K$ entering the ansatz for $\zeta$. Therefore, the formulas presented in this appendix should be understood as the general definitions valid for a given choice of $K$.

\section{Appendix}
\label{AppendixC}
\setcounter{equation}{0}
 The $\phi^4$ model in one-dimensional flat space, for $A=\mathrm{const}$ and $C=\mathrm{const}$, is defined, in the static sector, by the equation
\begin{equation} 
-\partial_x (C \partial_x \phi(x)) + A \phi(\phi^2-1)=0.
\end{equation}
It possesses the solution
\begin{equation} 
\phi(x)=\tanh \left( \frac{1}{\sqrt{2}} \sqrt{\frac{A}{C}}(x-x_0)
\right).
\end{equation}
In our case, in the presence of gravity, if we remove all $y$-dependence by assuming $y=\mathrm{const}$, i.e. eliminating all derivatives with respect to $y$, then the field equation in the static case takes the form
\begin{equation} 
- G \partial_x \left( G (1+\frac{y^2}{r^2}F) \partial_x
\phi\right) +  A \phi(\phi^2-1)=0 .
\end{equation}
Assuming for the moment that $G=\mathrm{const}$ at the position of the kink, where $r=R=\mathrm{const}$, we obtain
\begin{equation} 
- \partial_x \left( G^2 (1+\frac{y^2}{R^2}F) \partial_x
\phi\right) +  A \phi(\phi^2-1)=0.
\end{equation}
Therefore, by analogy, identifying
$C=G^2
(1+\frac{y^2}{R^2}F)$, where $G=\sqrt{\frac{A(R)}{B(R)}}$, we assume the ansatz
\begin{equation} 
\phi(x,y)=\tanh \left( \frac{1}{\sqrt{2}}
\sqrt{\frac{B}{1+\frac{y^2}{R^2}F}}\, (x-x_0) \right).
\end{equation}
Promoting this ansatz to two dimensions and taking into account the motion of the kink, we introduce the Lorentz factor $\gamma$ and write
\begin{equation} 
\phi(t,x,y)=\tanh \left( \frac{1}{\sqrt{2}}
\sqrt{\frac{B(R)}{1+\frac{y^2}{R^2}F(R)}}\,\gamma(t,y)\,(x-X(t,y))
\right),
\end{equation}
where $R^2=X(t,y)^2+y^2$.
This motivates the ansatz used in this article.

\FloatBarrier
\section{Appendix}
\label{AppendixD}
\setcounter{equation}{0}

To provide a more complete picture of the kink-front dynamics and to further assess the applicability of the effective descriptions, we present additional numerical results for larger masses of the gravitating object, other stellar radii and higher initial velocities of the kink front. These simulations extend the parameter range explored in the main text and offer further insight into the behavior of the kink front under more demanding dynamical conditions. To maintain the clarity and conciseness of the main discussion, we have collected these supplementary results in the present appendix. Particular attention is paid to the comparison between the full field model and the standard and modified effective models, allowing us to examine how the accuracy of the effective descriptions changes as the gravitational interaction becomes stronger and the initial velocity increases.

\begin{figure}[h!]
    \centering
    \includegraphics[width=0.8\linewidth]{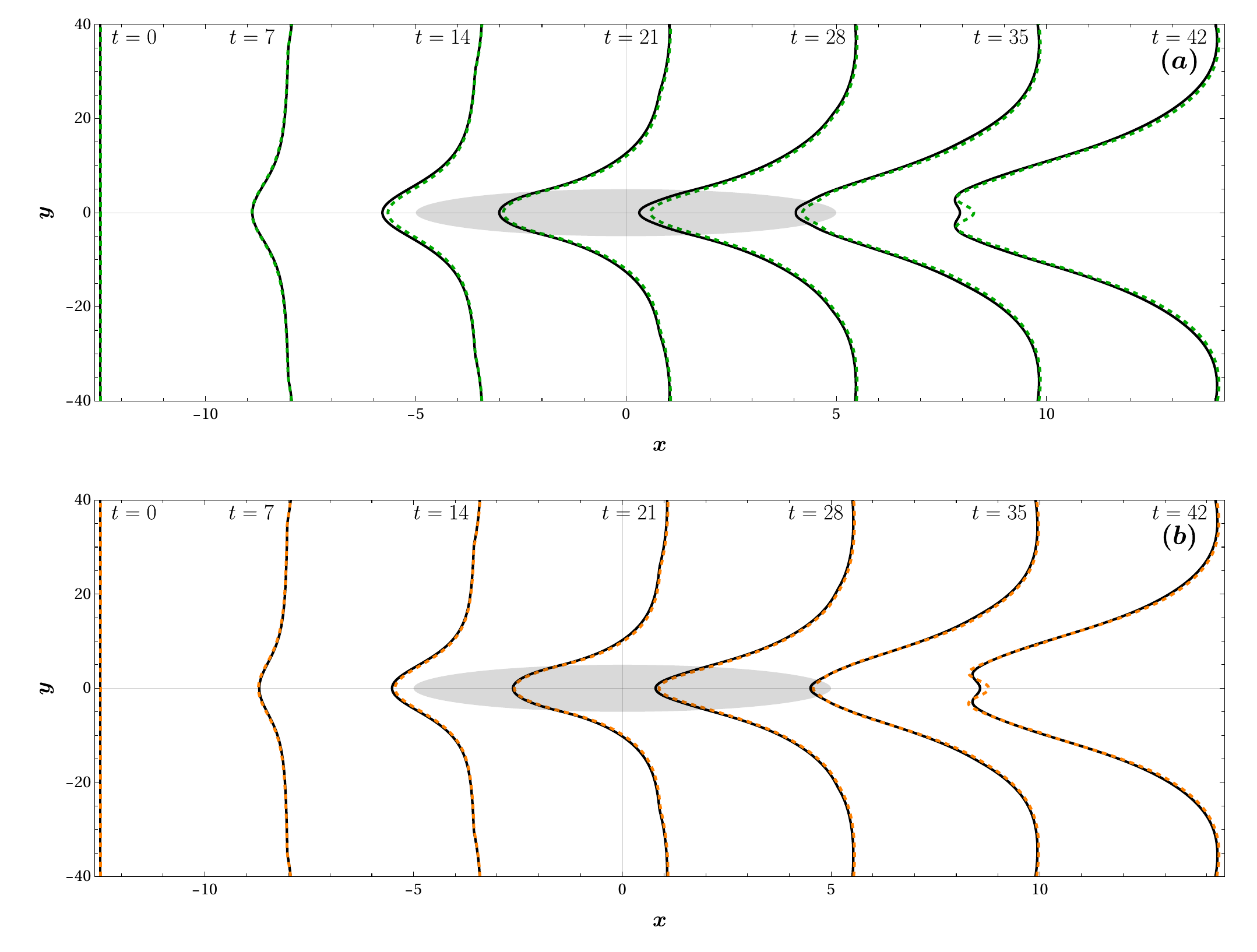}
    \caption{Evolution of the kink front, defined by the $\phi=0$ contour, in the gravitational field of a star with mass $M_s=1.3$ and radius $R_s=5$. The front is initially located at $X_0=-12.5$ and propagates along the positive $x$-direction with an initial velocity $v_0=0.65$. Panels (a) and (b) compare the full field results with the predictions of the standard and modified effective models, respectively. In both panels, the solid black curve represents the full field solution, while the dashed curves indicate the effective-model predictions: green in panel (a) for the standard model and orange in panel (b) for the modified model.}
    \label{fig_10}
\end{figure}

Figure \ref{fig_10} illustrates the evolution of the kink front propagating through the gravitational field of a star with mass $M_s=1.3$ and radius $R_s=5$. The front is initially located at $X_0=-12.5$ and moves along the positive $x$-direction with a relatively high initial velocity, $v_0=0.65$. Panel (a) compares the predictions of the standard effective model with the full field results, while panel (b) presents the corresponding comparison for the modified effective model. In both panels, the full field evolution is represented by a solid black curve, whereas the effective-model predictions are shown by dashed curves: green for the standard model in panel (a) and orange for the modified model in panel (b).
The evolution reveals several interesting features of the interaction between the kink front and the gravitating object. As the front approaches the star, it undergoes a pronounced deflection away from it. After the front has passed through the stellar region, a similar outward deflection begins to develop in its central part, as is particularly evident at $t=42$. This behavior exhibits certain features reminiscent of an antigravitational-type interaction.
A comparison of the two panels also reveals minor differences in the accuracy of the effective descriptions. In panel (a), the standard effective model begins to predict a slightly faster propagation of the central part of the front at approximately $t=25$, leading to a gradually increasing deviation from the full field result. In contrast, the modified effective model shown in panel (b) remains in very good agreement with the full field evolution up to $t=42$, when a small discrepancy becomes visible near the center of the front. Overall, both effective models reproduce the main features of the kink-front dynamics reasonably well, even at the relatively high initial velocity considered here. Nevertheless, the modified effective model provides a slightly more accurate description of the evolution, particularly in the central region where the gravitational interaction has the strongest influence.

\begin{figure}[h!]
    \centering
    \subfloat{{\includegraphics[width=0.45\linewidth]{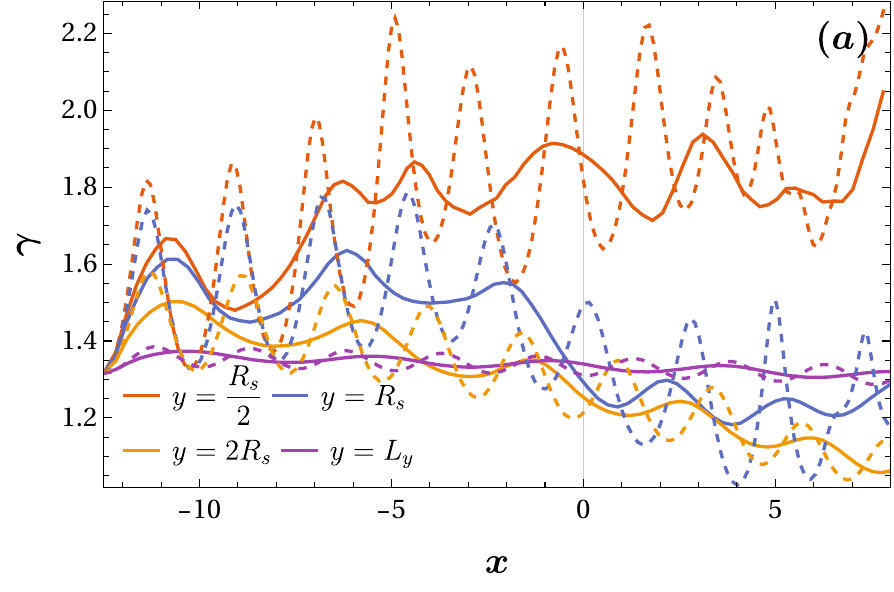}}}
    \quad
    \subfloat{{\includegraphics[width=0.45\linewidth]{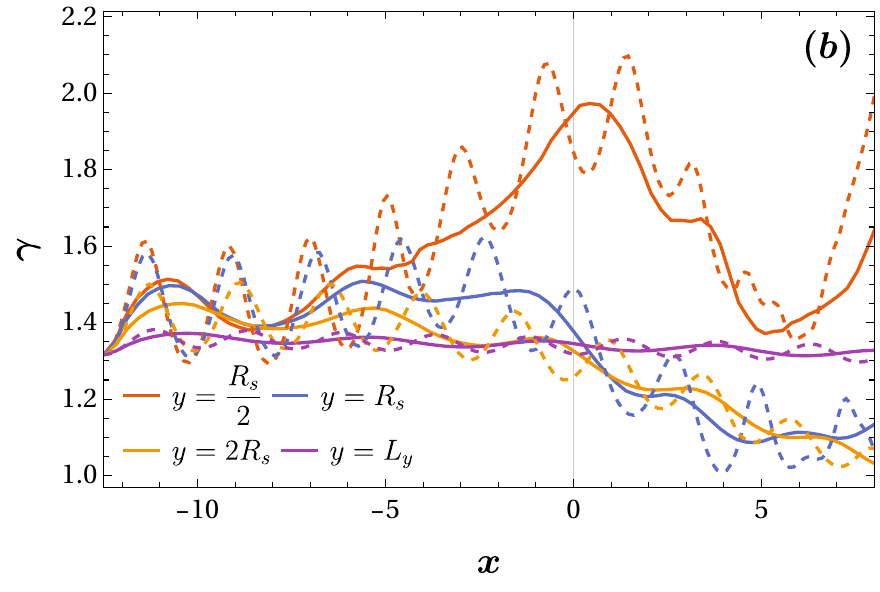}}}
    \caption{Panel (a) compares the time dependence of the dynamical variable $\gamma$ obtained from the standard effective model, shown by dashed curves, with the corresponding full field results, shown by solid curves, at the cross-sections $y=R_s/2$, $R_s$, $2R_s$, and $L_y$. Panel (b) presents the analogous comparison for the modified effective model, again using dashed lines for the effective-model predictions and solid lines for the full field results. In both panels, the star has mass $M_s=1.3$ and radius $R_s=5$, while the kink front is initially located at $X_0=-12.5$ and moves with velocity $v_0=0.65$.
    }
    \label{fig_11}
\end{figure}

Figure \ref{fig_11} presents the evolution of the dynamical variable $\gamma$ for the same parameter set $M_s=1.3$, $R_s=5$, $X_0=-12.5$, and $v_0=0.65$. The results of the full field model are confronted with the predictions of the standard effective description in panel (a) and with those of the modified effective model in panel (b). Solid curves denote the full field calculations, while dashed curves correspond to the reduced models. The comparison is carried out at four representative transverse positions, namely $y=R_s/2$ (orange), $y=R_s$ (blue), $y=2R_s$ (yellow), and $y=L_y$ (violet). 
It can be seen that, for high kink velocities, both effective models, represented by dashed curves, exhibit relatively strong oscillations around the values predicted by the full field model (solid curves). Interestingly, the initial condition based on the standard ansatz produces slightly more pronounced oscillations in the full field dynamics at the beginning of the evolution than the initial condition constructed using the modified ansatz. This observation suggests that the modified ansatz introduces less excess energy into the system than its standard counterpart.
The evolution of $\gamma$ itself exhibits rather complex behavior. Nevertheless, the decrease in $\gamma$ observed in some cross-sections, particularly those located farther from the stellar center, appears to have a predominantly kinematic origin, associated with the deceleration of the kink front. In contrast, the increase in $\gamma$ observed in the most central cross-section seems to be primarily dynamical in nature, possibly reflecting changes in the front thickness induced by accelerations arising from the gravitational interaction. A striking feature of the oscillations arising at high initial front velocities ($v_0=0.65$) is the pronounced discrepancy between the oscillation frequencies obtained in the effective and full field models (Fig. \ref{fig_11}). At low initial velocities ($v_0=0.3$), the differences in the oscillation frequencies are small during the initial stage of evolution, as illustrated for example in Fig. \ref{fig_07}. Since radiative effects are expected to be negligible in the low-velocity regime and the adopted ansätze do not account for radiation or its backreaction on the front dynamics, the observed discrepancies suggest that the validity of the proposed effective models in describing the dynamics of the variable $\gamma$ is essentially restricted to low front velocities.

\begin{figure}[h!]
    \centering
    \includegraphics[width=0.8\linewidth]{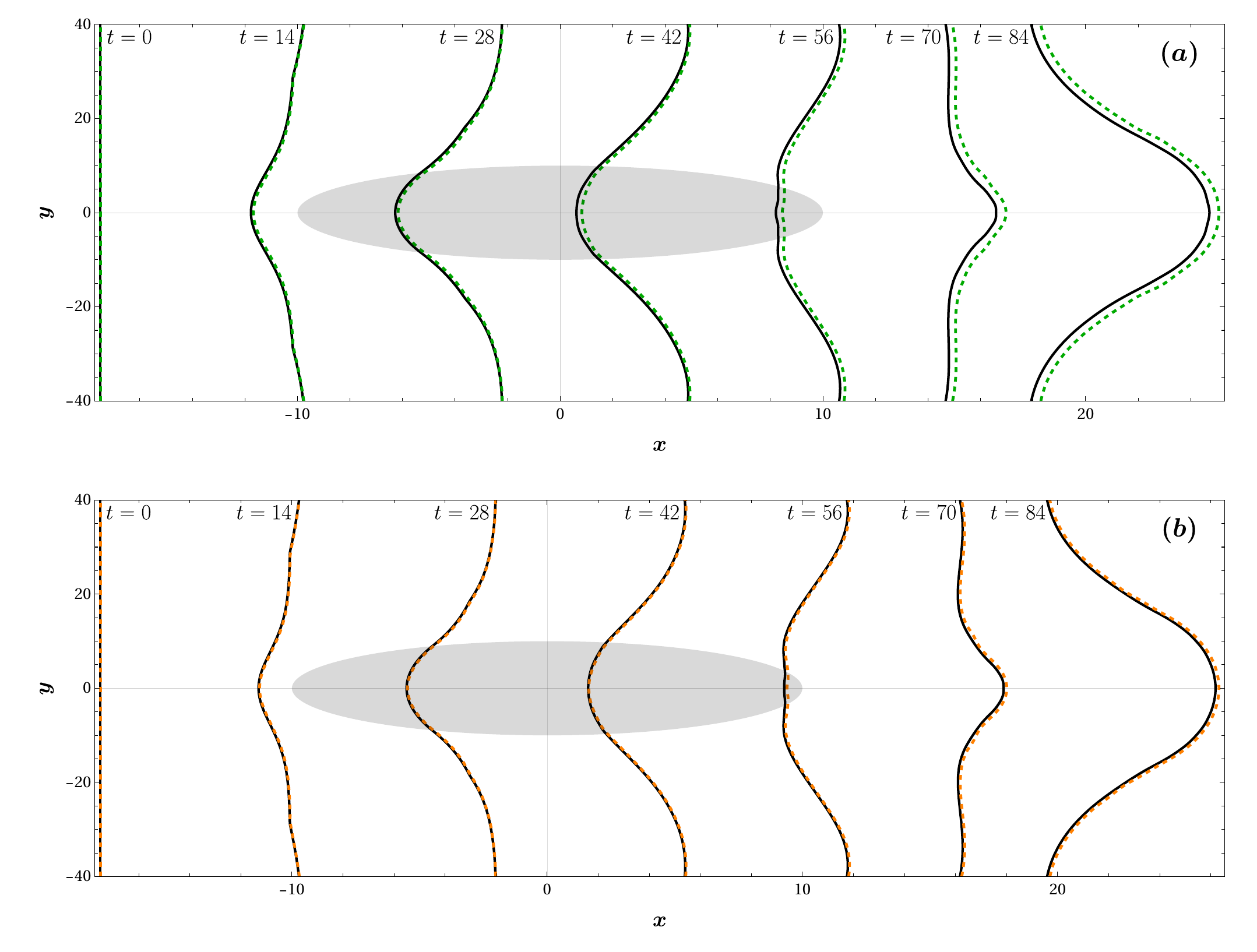}
    \caption{Evolution of the kink front, defined by the $\phi=0$ contour, in the gravitational field of a star with mass $M_s=2$ and radius $R_s=10$. The front is initially located at $X_0=-17.5$ and propagates along the positive $x$-direction with an initial velocity $v_0=0.5$. Panels (a) and (b) compare the full field results with the predictions of the standard and modified effective models, respectively. In both panels, the solid black curve represents the full field evolution, while the dashed curves indicate the effective-model predictions: green in panel (a) for the standard model and orange in panel (b) for the modified model.}
    \label{fig_12}
\end{figure}

\begin{figure}[h!]
    \centering
    \subfloat{{\includegraphics[width=0.45\linewidth]{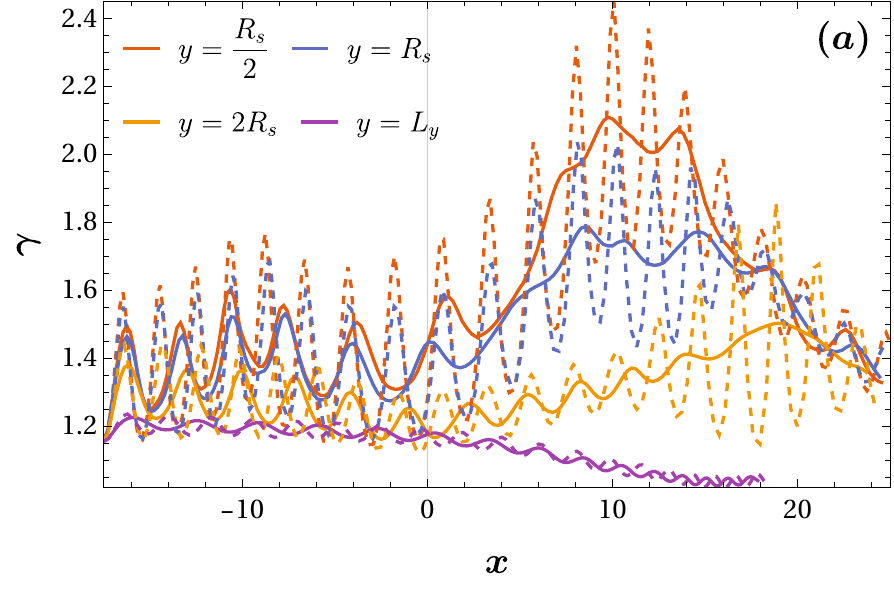}}}
    \quad
    \subfloat{{\includegraphics[width=0.45\linewidth]{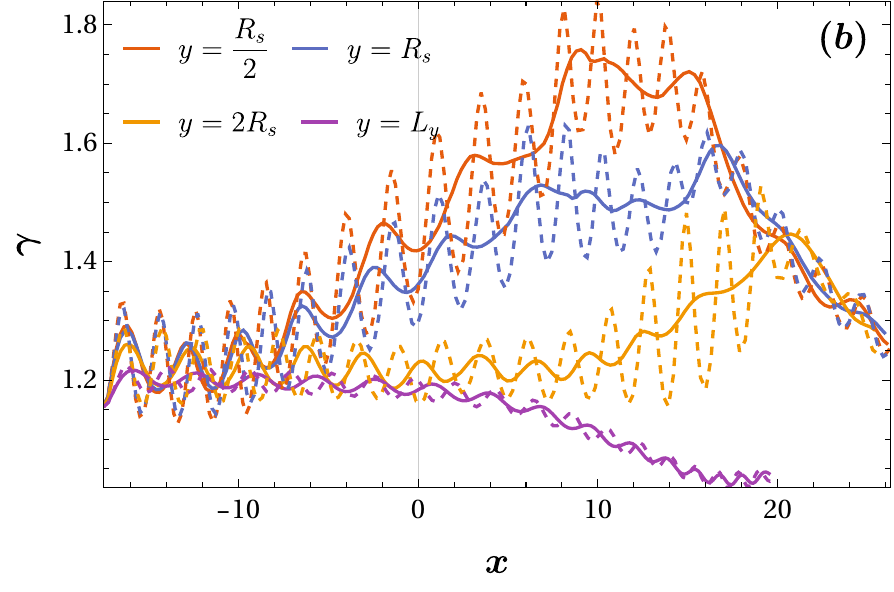}}}
    \caption{The evolution of the width-related variable $\gamma$ is examined at four transverse locations, $y=R_s/2$, $R_s$, $2R_s$, and $L_y$. In panel (a), predictions of the standard effective description are contrasted with the full field simulations, whereas panel (b) shows the same test for the modified effective approach. Dashed curves denote the effective-model results and solid curves the full field data. The simulations correspond to $M_s=2$, $R_s=10$, $X_0=-17.5$, and $v_0=0.5$.
}
    \label{fig_13}
\end{figure}

The final parameter investigated in our analysis is the radius of the object generating the gravitational field. The corresponding numerical results are presented in Figs. \ref{fig_12} and \ref{fig_13}. Figure \ref{fig_12} illustrates the evolution of the kink front for a star with a relatively large radius, $R_s=10$, and mass $M_s=2$. To account for the increased stellar radius, the initial position of the front is shifted farther from the star, to $X_0=-17.5$, while its initial velocity is set to $v_0=0.5$. Panel (a) compares the full field results with the predictions of the standard effective model, whereas panel (b) presents the corresponding comparison for the modified effective model. In both panels, the full field evolution is represented by a solid black curve, while the effective-model predictions are shown by dashed curves: green for the standard model in panel (a) and orange for the modified model in panel (b).
The comparison reveals a clear difference in the accuracy of the two effective descriptions. As shown in panel (a), the standard effective model overestimates the propagation velocity of the kink front, with noticeable deviations from the full field results already developing as the front passes through the stellar region. In contrast, the modified effective model, illustrated in panel (b), follows the full field evolution considerably more closely, providing a significantly more accurate description of the front dynamics under the same conditions.
Another characteristic feature of the evolution is the deflection of the kink front away from the star, observed both before the front enters the stellar region and after it has passed through it. This behavior is particularly pronounced for the larger stellar radius considered here and exhibits features reminiscent of an antigravitational-type interaction. Importantly, both effective descriptions reproduce this qualitative behavior, although the modified model provides a substantially better quantitative agreement with the full field simulations.

Figure \ref{fig_13} provides a detailed comparison of the time dependence of $\gamma$ obtained from the full field simulations and the two effective approaches. The calculations correspond to a star with mass $M_s=2$ and radius $R_s=10$, with the kink initially located at $X_0=-17.5$ and moving at velocity $v_0=0.5$. The standard and modified effective models are examined separately in panels (a) and (b), respectively. In each panel, the full field results are represented by solid curves, while the effective-model predictions are shown by dashed curves. Four transverse sections are considered: $y=R_s/2$ (orange), $y=R_s$ (blue), $y=2R_s$ (yellow), and $y=L_y$ (violet).
The most striking feature of the evolution is the pronounced increase in $\gamma$ in the vicinity of the star, particularly in the central regions of the kink front. This behavior appears to be primarily dynamical rather than kinematic in origin. A plausible explanation is that the gravitational interaction, which effectively repels the kink front from the star, produces a local compression of the domain wall, leading to a substantial increase in $\gamma$. In contrast, a gradual decrease in $\gamma$ is observed only sufficiently far from the star, most clearly in the outermost cross-section at $y=L_y$. This reduction is likely associated with a kinematic effect, reflecting the deceleration of the propagating front rather than a significant deformation of its internal structure.
Another characteristic feature is the oscillatory behavior of the effective-model predictions relative to the full field results. These oscillations become particularly pronounced in the cross-sections closest to the stellar center. 
{In the effective model, they arise from the failure of the ansatz to minimize the energy. Similarly, in the full field model, the subsequent evolution is governed by the choice of initial conditions, which in the present case are consistent with the ansätze. }
Moreover, the full field simulations initialized using the standard ansatz exhibit stronger oscillations at early times than those based on the modified ansatz. This difference suggests that the modified ansatz provides an initial configuration closer to the dynamically preferred field profile, thereby introducing less excess energy into the system. {The discrepancy between the oscillation periods obtained in the effective and full field models has a similar origin to that observed in Fig. \ref{fig_11}.}

\section{Appendix}
\label{AppendixE}
\begin{figure}[h!]
    \centering
    \subfloat{{\includegraphics[width=0.4\linewidth]{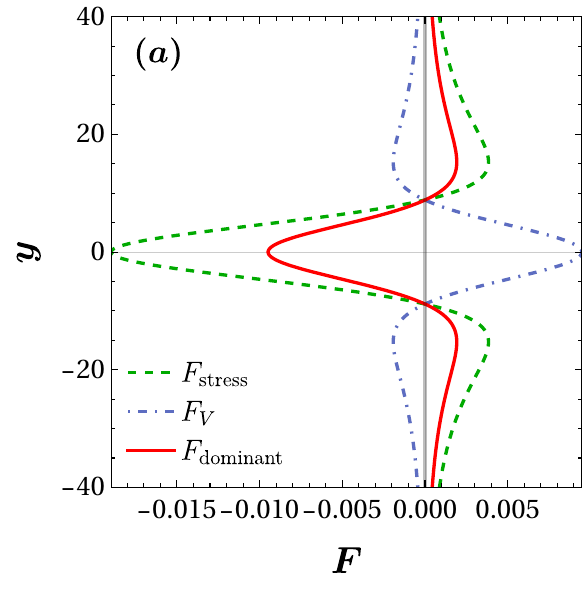}}}
    \quad
    \subfloat{{\includegraphics[width=0.4\linewidth]{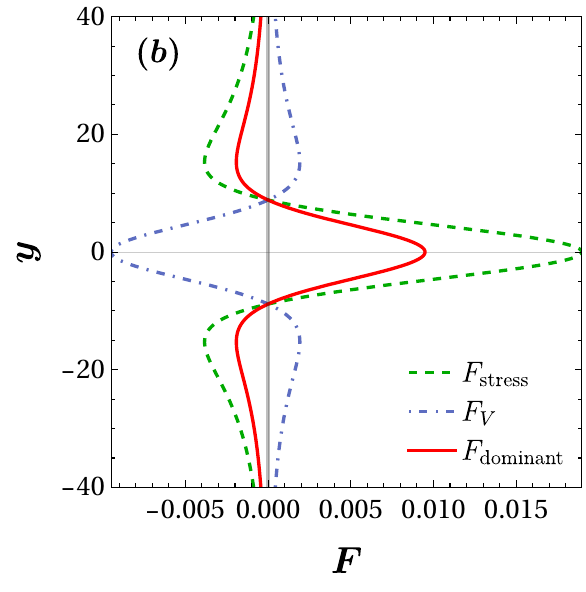}}}
    \caption{Spatial distributions of the stress-induced force
$F_{\mathrm{stress}}$ (dashed green line), the potential
force $F_V$ (dash-dotted blue line), and their sum
$F_{\mathrm{dominant}}$ (solid red line), calculated
using Eqs.~\eqref{dy-kappa-exterior-approx},  \eqref{force-potential-approx}, and  \eqref{force-sum} for $M=1.5$ and
$v_0=0.3$. Panels (a) and (b) correspond to the kink
front initially located on the left ($X_0=-12.5$)
and right ($X_0=12.5$) sides of the star, respectively.
The resultant force distribution illustrates the mechanism
responsible for the apparent repulsion of the kink front
by the star.}
    \label{fig_14}
\end{figure}

\setcounter{equation}{0}
We have numerically estimated the orders of magnitude
of the individual terms appearing in the 
equation of motion \eqref{eq-X}. During the initial stage of the front evolution, two effects
play a decisive role in determining the signs of the force
contributions appearing in the effective equations of motion.
In what follows, we examine these two effects in detail:
the spatial variation of the geometrically induced transverse
stress and the gradient of the effective potential.
We restrict our analysis to the case $K=1$, which is
more amenable to analytical treatment, since the outward
bending of the front away from the star is clearly observed
in both cases, $K=1$ and $K\neq 1$.
To understand the physical role of the coefficient $\kappa$,
we consider the contribution to the effective energy density
associated with the local slope of the front (see \eqref{E-eff})
\begin{equation}
\mathcal E_{\alpha,\kappa}
=
\frac12\alpha(\partial_y X)^2
+
\kappa\,\partial_y X,
\end{equation}
where the coefficients $\alpha$ and $\kappa$ are given by Eqs. \eqref{alpha} and \eqref{kappa}, respectively.
The generalized transverse stress associated with this
energy density is defined as
\begin{equation}
\sigma_X=
\frac{\partial\mathcal E_{\alpha,\kappa}}
{\partial(\partial_y X)}
=\alpha\partial_y X+\kappa.
\end{equation}
While $\alpha$ plays a role analogous to the tension of
a classical string, $\kappa$ represents an additional
transverse stress induced by the spatial geometry,
which may be present even for a straight front.
Minimizing $\mathcal E_{\alpha,\kappa}$ with respect to
the local slope, while keeping $\alpha$ and $\kappa$ fixed,
we obtain
\begin{equation}
\sigma_X =\alpha\partial_y X+\kappa=0,
\qquad
\frac{\partial^2\mathcal E_{\alpha,\kappa}}
{\partial(\partial_y X)^2}=\alpha>0.
\end{equation}
For $K=1$, the coefficient $\alpha$ is positive since
both $A$ and $B$ are positive outside the star, making
the integrand in Eq.~\eqref{alpha} manifestly positive.
Consequently, the locally preferred slope is given by
\begin{equation}
(\partial_y X)_{\mathrm{pref}}=-\frac{\kappa}{\alpha}.
\end{equation}
Thus, the front locally favors an orientation for which
the transverse stress associated with its deformation
exactly compensates the geometrically induced transverse
stress.
The spatial variation of the generalized transverse stress
gives rise to the force contribution (see appropriate terms in \eqref{eq-X})
\begin{equation}
F_{\mathrm{stress}}=\partial_y\sigma_X
=\alpha\partial_y^2 X
+(\partial_y\alpha)\partial_y X+\partial_y\kappa.
\end{equation}
For $K=1$, the geometrically induced transverse stress
is given by \eqref{kappa}
\begin{equation}
\label{kappaK1}
\kappa=\frac{1}{2}\int_{-\infty}^{\infty}
\sqrt{\frac{A}{B}}\,\gamma^2\,
F\frac{xy}{r^2}\operatorname{sech}^4\zeta\,dx .
\end{equation}
To examine the initial stage of the front evolution,
we consider a straight front of spatially uniform thickness,
i.e., $\partial_y X=0$ and $\partial_y\gamma=0$.
Under these conditions, only the contribution
$\partial_y\kappa$ remains in $F_{\mathrm{stress}}$.
Using the exterior Schwarzschild metric and changing
the integration variable from $x$ to $\zeta$, we obtain
\begin{equation}
\label{dy-kappa-exterior}
\partial_y\kappa=\sqrt{2}M_s\gamma
\int_{-\infty}^{\infty}
\frac{u(u^2-2y^2)}{(u^2+y^2)^{5/2}}
\operatorname{sech}^4\zeta\,d\zeta,
\end{equation}
where $u=X+\sqrt{2}\zeta/\gamma$.
The function $\operatorname{sech}^4\zeta$ is strongly localized
around $\zeta=0$. Therefore, when the front is sufficiently
far from the origin, $|X|\gg\sqrt{2}/\gamma$, and the contribution
from the stellar interior is negligible, the remaining factors
in the integrand can be approximated by their values at
$\zeta=0$. This yields
\begin{equation}
\partial_y\kappa\simeq\sqrt{2}M_s\gamma
\frac{X(X^2-2y^2)}{(X^2+y^2)^{5/2}}
\int_{-\infty}^{\infty}\operatorname{sech}^4\zeta\,d\zeta.
\end{equation}
Evaluating the remaining integral, we arrive at the approximate
expression for the force arising from the spatial variation
of the geometrically induced transverse stress,
\begin{equation}
\label{dy-kappa-exterior-approx}
F_{\mathrm{stress}}=\partial_y\kappa\simeq
\frac{4\sqrt{2}}{3}M_s\gamma
\frac{X(X^2-2y^2)}{(X^2+y^2)^{5/2}}.
\end{equation}
To examine the force contribution associated with the effective
potential \eqref{V-eff}, we also consider the case $K=1$, for which the potential
reduces to
\begin{equation}
\label{V-eff-K1}
V=\frac14\int_{-\infty}^{\infty}
\sqrt{\frac{A}{B}}
\left(\gamma^2\frac{x^2+By^2}{r^2}+B\right)
\operatorname{sech}^4\zeta\,dx.
\end{equation}
During the initial stage of the evolution, when the front is
sufficiently far from the star, the contribution from the stellar
interior can be neglected. Using the exterior Schwarzschild
metric, for which $\sqrt{A/B}=A=1/B=1-2M_s/r$, and changing
the integration variable from $x$ to $\zeta$, we obtain
\begin{equation}
\label{V-eff-exterior}
V\simeq\frac{\sqrt{2}}{4\gamma}
\int_{-\infty}^{\infty}
\left(1+\gamma^2-2M_s\gamma^2
\frac{u^2}{(u^2+y^2)^{3/2}}\right)
\operatorname{sech}^4\zeta\,d\zeta.
\end{equation}
The effective potential is a base fo calculation of the gravitational force,
\begin{equation}
F_V=-\partial_X V.
\end{equation}
Differentiating with respect to $X$ while keeping $\gamma$
and $y$ fixed, we obtain
\begin{equation}
\label{force-potential-exterior}
F_V\simeq-\frac{M_s\gamma}{\sqrt{2}}
\int_{-\infty}^{\infty}
\frac{u(u^2-2y^2)}{(u^2+y^2)^{5/2}}
\operatorname{sech}^4\zeta\,d\zeta.
\end{equation}
As before, exploiting the strong localization of
$\operatorname{sech}^4\zeta$ around $\zeta=0$ and assuming
$|X|\gg\sqrt{2}/\gamma$, we approximate the remaining
factors in the integrand by their values at $\zeta=0$.
This yields
\begin{equation}
F_V\simeq-\frac{M_s\gamma}{\sqrt{2}}
\frac{X(X^2-2y^2)}{(X^2+y^2)^{5/2}}
\int_{-\infty}^{\infty}
\operatorname{sech}^4\zeta\,d\zeta.
\end{equation}
Evaluating the integral, we arrive at
\begin{equation}
\label{force-potential-approx}
F_V=-\partial_X V\simeq
-\frac{2\sqrt{2}}{3}M_s\gamma
\frac{X(X^2-2y^2)}{(X^2+y^2)^{5/2}}.
\end{equation}
Note that the two forces act in opposite directions and therefore partially cancel each other out.
Combining the two force contributions \eqref{dy-kappa-exterior-approx} and \eqref{force-potential-approx}, we obtain
\begin{equation}
\label{force-sum}
F_{\mathrm{dominant}}=F_{\mathrm{stress}}+F_V\simeq
\frac{2\sqrt{2}}{3}M_s\gamma
\frac{X(X^2-2y^2)}{(X^2+y^2)^{5/2}}.
\end{equation}
Thus, the geometrically induced stress contribution
dominates over the potential force, resulting in a net
outward-directed force contribution in the central region
of the front, $|y|<|X|/\sqrt{2}$.
The above force leads to a deformation of the front
as if it were repelled by the star.
If the front were initially located on the opposite side
of the star, its deformation would be reversed owing to
the reversal of the directions of the acting forces.
This mechanism is illustrated in Fig.~\ref{fig_14},
constructed on the basis of Eqs.~\eqref{dy-kappa-exterior-approx}, \eqref{force-potential-approx}, and \eqref{force-sum}
for $M=1.5$ and $v_0=0.3$, with (a) $X_0=-12.5$
and (b) $X_0=12.5$.
In accordance with the legend, the dashed green line
represents the stress-induced force $F_{\mathrm{stress}}$,
the blue dash-dotted line represents the potential force $F_V$,
and the solid red line represents their sum, denoted by
$F_{\mathrm{dominant}}$.
The left panel shows the force distribution when the front
is initially placed on the left-hand side of the star,
whereas the right panel corresponds to the front initially
placed on the right-hand side.
The shape of the red curve, representing the spatial
distribution of the resultant force, is in very good
qualitative agreement with the shape of the kink front
observed in the numerical simulations.

\FloatBarrier
\printbibliography

\end{document}